\documentclass[sigconf, nonacm]{acmart}

\usepackage{pvldb}% VLDB/PVLDB formatting overrides, see pvldb.sty for details.
\renewcommand\vldbdoi{XX.XX/XXX.XX}
\renewcommand\vldbpages{XXX-XXX}
\renewcommand\vldbavailabilityurl{https://anonymous.4open.science/r/PRISM-submit/}

\usepackage{algorithm}
\usepackage{algpseudocode}
\usepackage{graphicx}
\usepackage{subcaption}

\begin{document}
\title{PRISM: Dynamic Pricing System for Vector Retrieval Services}

%%
%% The "author" command and its associated commands are used to define the authors and their affiliations.

\author{Xueya Zhang}
\affiliation{%
  \institution{University of Chinese Academy of Sciences (ICT,CAS)}
  \city{Beijing}
  \country{China}
}
\email{zhangxueya21@mails.ucas.ac.cn}

\author{Guoxin Kang}
\affiliation{%
  \institution{Institute of Computing Technology, Chinese Academy of Sciences}
  \city{Beijing}
  \country{China}
}
\email{kangguoxin@ict.ac.cn}

\author{Lei Wang}
\authornote{Corresponding author.}
\affiliation{%
  \institution{Institute of Computing Technology, Chinese Academy of Sciences}
  \city{Beijing}
  \country{China}
}
\email{wanglei\_2011@ict.ac.cn}

\author{Wanling Gao}
\affiliation{%
  \institution{Institute of Computing Technology, Chinese Academy of Sciences}
  \city{Beijing}
  \country{China}
}
\email{gaowanling@ict.ac.cn}

\author{Zhouning Tan}
\affiliation{%
  \institution{Beijing Wuzi University}
  \city{Beijing}
  \country{China}
}
\email{tzn06021@gmail.com}

\author{Jianfeng Zhan}
\affiliation{%
  \institution{Institute of Computing Technology, Chinese Academy of Sciences}
  \city{Beijing}
  % \state{Beijing}
  \country{China}
}
\email{zhanjianfeng@ict.ac.cn}

\begin{abstract}
Dynamic pricing can improve the reward of vector retrieval services by balancing retrieval quality, computational cost, and buyer demand. This presents two main challenges: (1) selecting an appropriate retrieval configuration for each query with low online overhead, and (2) accurately and interpretably learning marketplace demand, including buyers' willingness to pay and their sensitivity to retrieval quality and latency.
However, existing state-of-the-art methods fall into two extremes. Static methods avoid online exploration but cannot adapt to constantly changing marketplace demand. Online methods adopt black-box multi-armed bandits to explore retrieval configurations and prices, resulting in cold-start inefficiency and poor interpretability.

To address these challenges, we propose PRISM (PRIcing-SysteM), a dynamic pricing system that separates offline-profileable system information from unobservable marketplace demand learned online and integrates both to jointly optimize retrieval configurations and prices for each query. 
PRISM profiles retrieval configurations offline, enabling low-cost evaluation of candidate configurations for each query while executing only the final selected one. To learn marketplace demand, PRISM uses a two-dimensional probit model to estimate buyers' willingness to pay from acceptance feedback. It further uses a three-dimensional residual logit model to estimate market sensitivity to retrieval quality and latency from post-retrieval satisfaction feedback. By considering both buyer acceptance and satisfaction, PRISM estimates the expected reward of each retrieval configuration–price plan and selects the best one.
% Extensive experiments on the FAISS backend show that PRISM increases average pricing reward by X\%, reduces cumulative regret by Y\%, and decreases retrieval latency by Z\%.
Extensive experiments across five datasets show that PRISM consistently outperforms baselines, improving average reward by 32.45\%-94.56\%, reducing cumulative regret by 72.69\%-83.16\%, and decreasing end-to-end pricing latency by 26.53\%-42.42\% compared with the state-of-the-art VTHB. All code and results are available at \url{https://anonymous.4open.science/r/PRISM-submit/}.
\end{abstract}
\maketitle

\vldbtopmatter

\section{Introduction}

\textbf{Background and Challenges.} Vector retrieval is increasingly
used in large language models~\cite{khandelwal2019generalization,borgeaud2022improving},
retrieval-augmented generation~\cite{guu2020retrieval,lewis2020retrieval},
and multimodal applications~\cite{radford2021learning,girdhar2023imagebind}.
Pricing is essential
to vector retrieval services because it connects resource consumption,
platform reward, and buyer experience~\cite{cong2022data,cheng2026trading}. In a vector retrieval
marketplace, queries vary in retrieval difficulty, and each query
can be served using different retrieval configurations, resulting in
different trade-offs among recall, latency, and computational
costs~\cite{zhang2023learning,yang2021tao}.
Unlike traditional query optimization, which primarily focuses on
retrieval efficiency~\cite{chaudhuri1998overview}, a vector marketplace
must jointly optimize the retrieval efficiency and price for each
query~\cite{cheng2026trading}. This optimization
must account for not only retrieval performance and computational
cost but also buyers' willingness to pay and satisfaction with the
retrieval service. This introduces two main challenges.

\begin{figure}[h]
  \centering
  \includegraphics[width=0.95\linewidth]{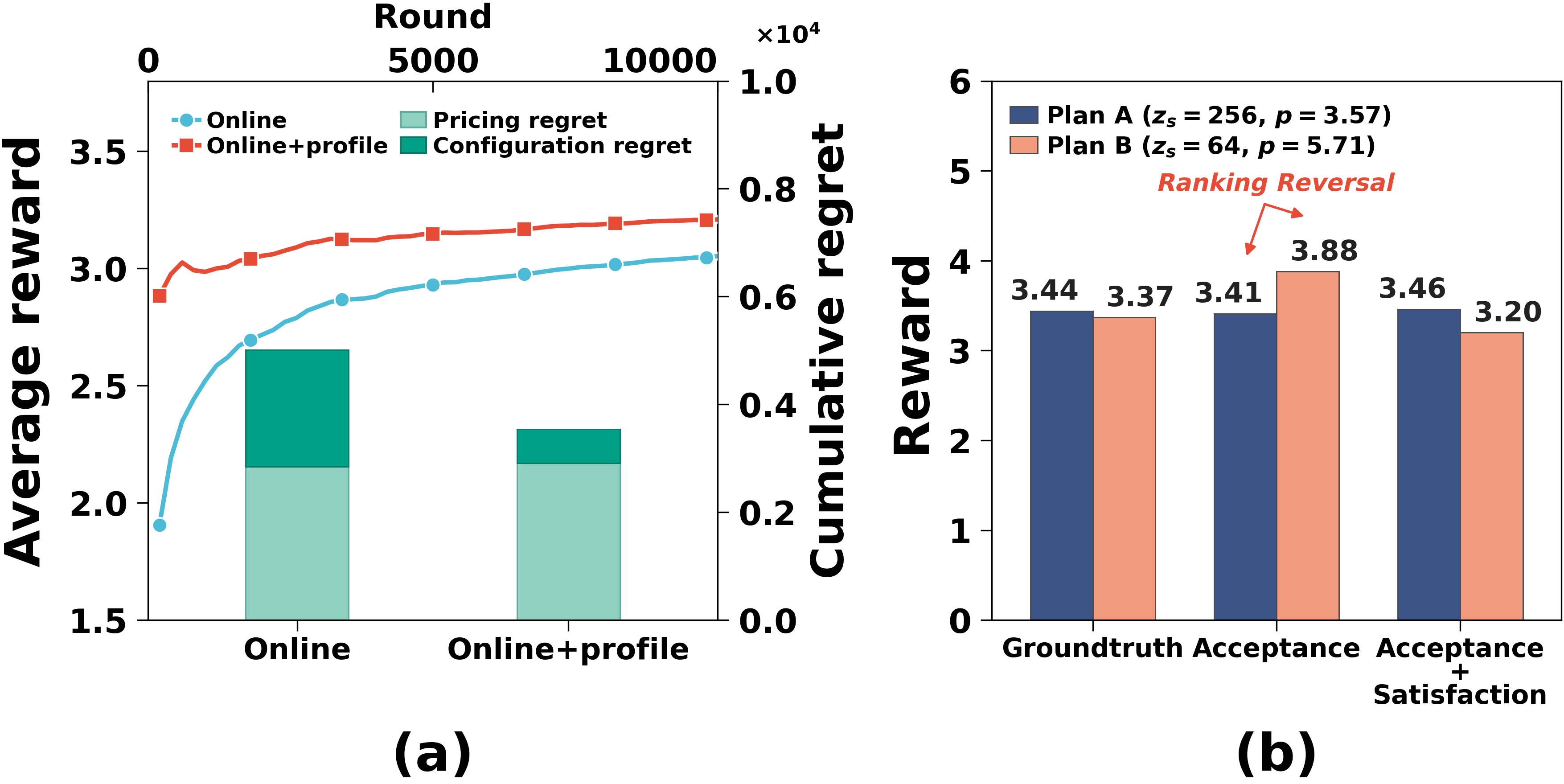}
  \caption{Effects of offline profiling and satisfaction feedback. Figure (a) shows the varies adding offline profiling to the online strategy VTHB~\cite{cheng2026trading}. Over the first $1,000$ rounds the average reward rises from $2.48$ to $2.89$ and configuration regret falls from $2,217$ to $967$. 
Figure (b) compares two plans whose true rewards are $3.44$ and $3.37$ with different configuration and price. The estimate that the strategy only using acceptance gives $3.41$ and $3.88$ and reverses their order, while the strategy using acceptance and satisfaction gives $3.46$ and $3.20$ and keeps the order.}
  \Description{Panel (a) corresponds to Limitation 1 and shows the benefit of offline profiling. Panel (b) corresponds to Limitation 2 and compares considering only acceptance with considering both acceptance and satisfaction.}
  \label{fig:motivation}
\end{figure}

\textbf{Challenge 1: How to generate an appropriate retrieval
configuration for each query with low online overhead.} A
straightforward approach is to evaluate multiple candidate retrieval
configurations for each query to determine their recall, latency,
and computational cost. However, evaluating these configurations
through actual retrieval incurs extra computational overhead and
latency~\cite{li2020improving,yang2021tao}, potentially reducing the reward obtained from serving
buyers~\cite{zhang2023learning,cheng2026trading}.
The pricing system therefore needs to efficiently estimate the
recall, latency, and cost of candidate retrieval configurations
without executing them online, enabling the selection of appropriate
configuration--price plans for individual queries.

\textbf{Challenge 2: How to accurately and interpretably model
unobservable marketplace demand.}
Marketplace demand can be inferred from two distinct forms of buyer
feedback. A buyer's willingness to pay is unobservable and can only
be inferred from whether the buyer accepts a generated
configuration--price plan~\cite{shah2019semi}. In contrast,
satisfaction feedback is available only after the buyer accepts the plan and receives the retrieval results. While acceptance reflects the buyer's immediate purchasing decision, satisfaction reveals how the buyer values the delivered retrieval quality, potentially influencing future purchases~\cite{yi2014beyond}. The pricing system therefore needs to model these two forms of feedback separately to
capture both willingness to pay and satisfaction.

% 平台必须根据不完整的反馈学习市场需求。买方的支付意愿属于私有信息，并决定买方是否接受报价。只有当买方接受方案、收到检索结果和实测延迟，并评价已经完成的服务后，平台才能观测满意度。因此，接受和满意度描述交互中的不同阶段，并且对价格、检索质量和延迟具有不同反应。平台必须分别描述两种反馈，而不能将它们视为一个没有区分的收益信号。

\textbf{Limitations and Motivation.}
Existing pricing strategies for vector retrieval services are divided into two categories: static and dynamic pricing.
Static strategies rely on predefined rules or fixed retrieval configurations, limiting their ability to adapt to query-specific retrieval configurations and changing marketplace demand.
To overcome these limitations, state-of-the-art dynamic strategies
employ multi-armed bandit (MAB) algorithms~\cite{robbins1952some,lai1985asymptotically,auer2002finite} to optimize
configuration--price plans through online exploration
~\cite{auer2002finite,koren2017bandits}.
However, these strategies still face two limitations.
First, they rely entirely on online exploration to learn retrieval configurations based on reward, resulting in high cold-start overhead.
Second, they overlook buyer's satisfaction and rely solely on buyer acceptance, potentially leading to biased reward estimation.

\textbf{Motivation 1: Effectiveness of offline profiling.}
By profiling extensive retrieval traces offline, the system measures the recall and latency of each retrieval configuration and estimates its computational cost.  As shown in Fig.~\ref{fig:motivation}(a), incorporating offline profiling into VTHB~\cite{cheng2026trading}, the state-of-the-art MAB-based pricing method, increases the average reward over the first $1,000$ rounds from $2.48$ to $2.89$ and reduces configuration regret from $2,217$ to $967$. These results demonstrate that offline profiling can substantially reduce cold-start overhead.

\textbf{Motivation 2: Effectiveness of satisfaction feedback.}
The acceptance metric reflects the purchasing decision, while satisfaction captures the buyer's experience with the delivered retrieval quality.
As shown in Fig.~\ref{fig:motivation}(b), we compare two reward estimation strategies: Strategy only considers buyer acceptance, and Strategy considers both acceptance and satisfaction. For two configuration–price plans A and B with true rewards of $3.44$ and $3.37$, acceptance only Strategy estimates their rewards as $3.41$ and $3.88$, incorrectly reversing their ranking. In contrast,  acceptance with satisfaction Strategy estimates their rewards as $3.46$ and $3.20$, preserving the correct ranking. These results demonstrate that incorporating satisfaction feedback improves reward estimation and enables more reliable configuration–price selection.
% The acceptance metric reflects the purchasing decision, while satisfaction captures the buyer's experience with the delivered retrieval quality.
% As shown in Fig.~\ref{fig:motivation}(b), we compare two reward estimation strategies: Strategy A considers only buyer acceptance, while Strategy B considers both acceptance and satisfaction. For two configuration–price pairs with true rewards of $3.44$ and $3.37$, Strategy A estimates their rewards as $3.41$ and $3.88$, incorrectly reversing their ranking. In contrast, Strategy B estimates their rewards as $3.46$ and $3.20$, preserving the correct ranking. These results demonstrate that incorporating satisfaction feedback improves reward estimation and enables more reliable configuration–price selection.

%These findings motivate PRISM, which profiles retrieval configurations offline and learns marketplace demand from both acceptance and satisfaction feedback online, enabling efficient and accurate joint configuration and price optimization.

\begin{figure*}[t]
  \centering
  \includegraphics[width=0.75\textwidth]{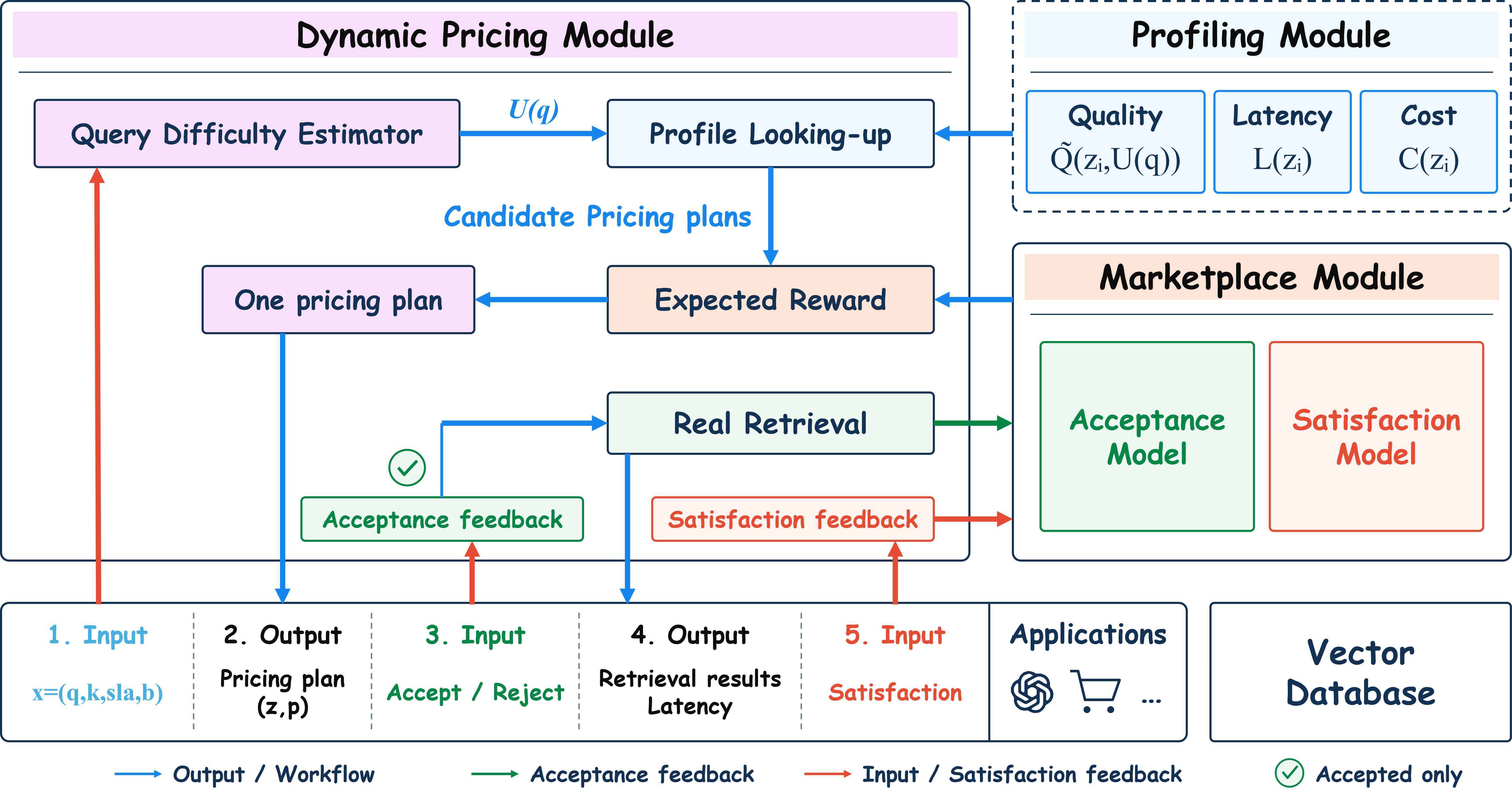}
  \caption{The overview of PRISM: PRISM separates system information measured offline from buyer information learned online, including the profiling module offline, the marketplace module online, and the dynamic pricing module online. Step 1 to step 5 show the complete interaction per-round.}
  \label{fig:prism-overview}
\end{figure*}

\textbf{Our Solution.}
Motivated by these findings, we propose \textbf{PRISM}, a dynamic pricing system that profiles extensive retrieval traces offline to measure the recall and latency of each retrieval configuration and estimate its computational cost.
These profiles enable low-cost estimates of candidate retrieval configurations for individual queries without repeated online execution.
Meanwhile, PRISM learns buyers' willingness to pay from acceptance feedback and their sensitivity to retrieval quality and latency from post-retrieval satisfaction feedback.
As shown in Figure~\ref{fig:prism-overview}, PRISM integrates offline retrieval profiles with online marketplace demand estimates to select the configuration–price plan that maximizes expected reward for each query.

The main contributions of this paper are summarized below.

First, we formulate the pricing problem for individual vector queries, considering retrieval quality, latency, computational cost, buyer acceptance, and satisfaction to maximize expected reward.
% we formulate the pricing problem for individual vector queries,  which captures the intrinsic trade-offs among system-level operational costs and unobservable market-level demands under a unified expected-reward maximization framework.“

Second, we propose PRISM, a dynamic pricing system that profiles retrieval performance and computational cost offline and learns marketplace demand online. PRISM models buyers' willingness to pay and their sensitivity to retrieval quality and latency from acceptance and satisfaction feedback, enabling efficient selection of configuration–price plans.

Third, we conduct extensive experiments on five datasets using HNSW~\cite{malkov2018efficient} and IVF-PQ~\cite{jegou2010product,johnson2019billion} indexes under diverse buyer distributions and query difficulties. Results show that PRISM outperforms state-of-the-art strategies in average reward, cumulative regret, and end-to-end pricing latency.

% 第三，我们在五个数据集的 HNSW 和 IVF-PQ 索引上构建评估套件，覆盖买方构成、查询难度和支付意愿分布偏差。实验结果表明，与具有竞争力的基线相比，PRISM 提高了平均定价收益，并降低了累计遗憾和端到端定价延迟。

\section{Related work}
\label{sec:related-work}
There has been much research on vector retrieval pricing, structured-data query pricing, and system-side performance and buyer-demand modeling. We discuss these related works in detail in the following subsections.
% PRISM builds on vector-query pricing~\cite{cheng2026trading},
% structured-data query pricing~\cite{koutris2015query,deep2017qirana,peng2025scalable},
% system-performance modeling~\cite{johnson2019billion,yang2021tao},
% and buyer-demand modeling~\cite{train2003discrete,wang2025dynamic}.
% These areas provide the foundations for joint configuration and
% price selection, offline profiling, and online market learning.

% PRISM 建立在向量查询定价、结构化数据查询定价、系统性能建模和买方需求建模的基础上。这些研究分别为配置与价格的联合选择、离线画像和在线市场学习提供基础。

%%%need to recheck

%strategy / methods 全文统一
\subsection{Vector query pricing}
\label{sec:rw-vector-pricing}

VTHB~\cite{cheng2026trading} is the state-of-the-art method for vector-data trading. It treats an approximate nearest-neighbor query as the product and jointly selects a retrieval configuration and a price. Its two-stage hierarchical bandit method first learns configurations through contextual exploration and then learns price responses. 
% The reward $r_t=s_t(p_t-c_t)$ combines post-transaction feedback with the profit margin.

% VTHB 是与向量数据交易最直接相关的工作。它将近似最近邻查询视为交易对象，并联合选择检索配置和价格。其两阶段分层 bandit 方法先通过上下文探索学习配置，再学习价格反馈。收益 $r_t=s_t(p_t-c_t)$ 将交易后反馈与利润空间结合起来。

%%tan 增加6个vthb 基本策略
In the absence of directly comparable methods for vector-data trading, VTHB constructs six representative baselines~\cite{cheng2026trading}, grouped by whether they address retrieval configuration or pricing. For retrieval, static configuration (STCF) fixes the search parameters and represents a non-adaptive system~\cite{malkov2018efficient}, whereas random
configuration (RDCF) samples configurations uniformly and provides a reference for unguided selection~\cite{bergstra2012random}. For pricing, static pricing (STP) posts a fixed price~\cite{babaioff2015dynamic} and random pricing (RDP) samples uniformly from a price range~\cite{bertsimas2006dynamic}; neither learns from buyer responses. Linear pricing (LinP) fits a linear response curve~\cite{li2010contextual}, while convex pricing (ConP) uses a convex model to capture nonlinear responses~\cite{suggala2024second}. The latter two therefore test whether a simple fitted demand model improves on fixed or random prices. These six strategies are experimental baselines constructed by VTHB, rather than six separate approaches to jointly learning retrieval and pricing.

\subsection{Structured data query Pricing}
\label{sec:rw-structured-pricing}
Structured-data query pricing includes rule-based static pricing and feedback-driven dynamic pricing~\cite{koutris2015query,niu2020online,koren2017bandits}. Under static pricing, the seller specifies base prices or a pricing function in advance, and the system derives each query's price from the information it reveals. Koutris et al.~\cite{koutris2015query}
formalized this approach through arbitrage freedom and query dependency. QueryMarket~\cite{koutris2013toward} implemented the framework, QIRANA~\cite{deep2017qirana} broadened its SQL query support, and ARIA~\cite{peng2025scalable} improved price-computation efficiency. Although prices can differ across queries and QueryMarket accounts for purchase history, these methods do not learn their pricing rules from buyer acceptance feedback. They also do not select approximate retrieval configurations for individual queries.

%tan 结构化数据查询定价包括基于规则的静态定价和基于反馈的动态定价。在静态定价中，卖方预先设定基础价格或定价函数，系统再依据每个查询披露的信息计算其价格。Koutris 等人通过无套利性和查询依赖关系形式化了这一思路。QueryMarket 实现了该框架，QIRANA 扩展了支持的 SQL 查询范围，ARIA 提高了价格计算效率。尽管不同查询的价格可以不同，定价时也可以考虑购买历史，这些方法并不根据买方的报价接受反馈学习定价规则；它们也不针对单次查询选择近似检索配置。

%% Structured-data pricing studies consistent price assignment based on query semantics and information relationships. Koutris et al.\ established an axiomatic framework based on arbitrage freedom and query dependency. QueryMarket, QIRANA, and ARIA extended this work toward practical systems, broader SQL classes, and more efficient computation. These methods provide important pricing principles but do not select approximate retrieval configurations for individual queries.

% 结构化数据定价根据查询语义和信息关系研究一致的价格分配。Koutris 等人建立了基于无套利性和查询依赖关系的公理化框架。QueryMarket、QIRANA 和 ARIA 将相关研究扩展到实际系统、更广泛的 SQL 查询类型和更高效的计算。这些方法提供了重要的定价原则，但不会为每条查询选择近似检索配置。

Dynamic pricing methods, by contrast, adapt posted prices using observed buyer feedback~\cite{niu2020online,koren2017bandits}. UCB~\cite{auer2002finite}, Thompson sampling~\cite{agrawal2013thompson}, and generalized linear methods~\cite{filippi2010parametric} have been studied alongside nonparametric~\cite{ye2024smoothness},
non-stationary~\cite{zhao2026high}, and heterogeneous-buyer methods~\cite{dynamic-market} under different market assumptions. Most choose a price given the observed context and learn the resulting demand response over time~\cite{dynamic-market}.

%query 定价系统建模方法
\subsection{System-side performance modeling and buyer demand modeling}
\label{sec:rw-system-demand}

System-performance research on IVF and product
quantization~\cite{jegou2010product,johnson2019billion},
HNSW~\cite{malkov2018efficient}, and adaptive parameter
selection~\cite{zhang2023learning,yang2021tao} shows that retrieval configurations create a measurable quality--latency trade-off. Systems such as FAISS~\cite{johnson2019billion} expose these parameters, while LEQAT~\cite{zhang2023learning}, VSAG~\cite{zhong2025vsag}, and learned optimization
methods~\cite{yang2021tao} use query context to guide configuration selection. PRISM adopts this measurement approach and stores latency, recall, and derived cost in profile tables for pricing.

% 关于 IVF、乘积量化、HNSW 和自适应参数选择的系统性能研究表明，检索配置会形成可测量的质量与延迟权衡。FAISS 等系统提供这些参数，LEQAT、VSAG 和学习型优化方法则使用查询上下文指导配置选择。PRISM 采用这种测量思路，并将延迟、召回和计算成本存入定价画像表。
According to ~\cite{dynamic-market}, there are heterogeneous buyers mixed in the marketplace.
Buyer-demand research uses random-utility, mixed-logit, probit, and generalized linear models to estimate latent preferences from transaction choices~\cite{train2003discrete,wang2025dynamic}. PRISM follows this structured approach.

\section{Problem definition}
\label{pd}
% 基于前文的讨论和对现有工作的分析，本章对本文所研究的问题进行形式化定义。我们首先阐述本文对向量检索任务和检索配置的定义，并在此基础上定义向量检索的动态定价问题，为后续章节的系统设计提供统一的问题框架。

% Based on the preceding discussion and analysis of existing work, this section formally defines the problem studied in this paper. We first define the vector retrieval task and its retrieval configurations, and then formulate the dynamic pricing problem for vector retrieval, establishing a unified problem framework for the subsequent system design.
This section defines and formulates the problem studied in this paper. Section~\ref{sec:retrieval-config} introduces the vector retrieval and its configurations that control retrieval behavior. Section~\ref{sec:dyn-pricing-problem} then defines the interaction between the dynamic pricing system and buyers in the marketplace and states the objective of dynamic pricing. These definitions provide a common basis for the PRISM design.

\subsection{Vector retrieval and configuration}
\label{sec:retrieval-config}

Vector retrieval finds vectors that are close to a query vector~\cite{indyk1998approximate,aumuller2020ann}. Given a dataset $D=\{\mathbf{x}_1,\ldots,\mathbf{x}_n\}\subset\mathbb{R}^{dim}$, a query set $Q\subset\mathbb{R}^{dim}$, a distance function $\delta$, and a positive integer $k$, approximate nearest-neighbor search returns an approximate set of the $k$ nearest vectors in $D$ for each query $\mathbf{q}\in Q$. Let $N_k(\mathbf{q})$ denote the exact set of the $k$ nearest neighbors under $\delta$, and let $\widetilde{N}_k(\mathbf{q})\subseteq D$ denote the approximate result set returned by an ANN algorithm.

Vector retrieval configurations control the behavior of an ANN
algorithm. We consider two representative indexes, which are
Hierarchical Navigable Small World graphs
(HNSW)~\cite{malkov2018efficient} and Inverted File indexes with
Product Quantization (IVF-PQ)
~\cite{jegou2010product,johnson2019billion}.
In this paper, we define a retrieval configuration as $z=(z_s,z_r)$, where $z_s$ is the search intensity and $z_r$ is the rerank width. 
The search intensity determines how extensively the index explores its search space, while the rerank width determines the number of candidate neighbors requested from the index in one search call. For HNSW, $z_s$ corresponds to the search expansion parameter $\texttt{efSearch}$, which bounds the candidate set maintained while traversing the graph~\cite{malkov2018efficient}. For IVF-PQ, $z_s$ corresponds to $\texttt{nprobe}$, which specifies the number of inverted lists examined at query time~\cite{jegou2010product,johnson2019billion}. The index first returns $z_r$ candidates using $z_s$, and the platform retains the top $k$ results for evaluation and delivery. 

For a query $\mathbf{q}$ and configuration $z$, let $\widetilde{N}_k(\mathbf{q},z)$ denote the returned result set. The pair $(\mathbf{q},z)$ has latency $L(z,\mathbf{q})$, computational cost $C(z,\mathbf{q})$, and retrieval quality $Q(z,\mathbf{q})$. PRISM derives cost from latency and measures quality by recall~\cite{aumuller2020ann}.
\begin{equation}
\mathrm{Recall}(\mathbf{q},z)=
\frac{|\widetilde{N}_k(\mathbf{q},z)\cap N_k(\mathbf{q})|}{k}.
\label{eq:recall}
\end{equation}
Increasing the search intensity generally improves retrieval quality, but it also increases computational cost and latency~\cite{jegou2010product,malkov2018efficient,
johnson2019billion,aumuller2020ann}. The configuration therefore determines the system-side trade-off that the pricing system must consider.

\subsection{Dynamic pricing for vector retrieval}
\label{sec:dyn-pricing-problem}

%xyadd: 这里要对完整的交互流程input output给出定义,最终目标是什么
This subsection formalizes one pricing round as a transaction interaction between the pricing system and the buyer~\cite{cheng2026trading,koren2017bandits}. 
The system selects each plan from the finite configuration set $\mathcal{Z}=\{(z_s^{(i)},z_r^{(i)})\}_{i=1}^{m}$ and a finite price set $\mathcal{P}$. 

In round $t\in\{1,\ldots,T\}$, the buyer first submits the public input $x_t=(\mathbf{q}_t,k_t,\mathrm{sla}_t,b_t)$, whose components are the query vector, the requested result count, the latency requirement, and the public budget. 
Let $\mathcal{X}$ denote the set of all such public inputs. The pricing policy is the mapping
\[
\pi:\mathcal{X}\to\mathcal{Z}\times\mathcal{P},
\]
which assigns one configuration and one price to the current public input. 
Before any retrieval, the pricing system selects one pricing plan $\Pi_t=(z_t,p_t)=\pi(x_t)$, where $z_t\in\mathcal{Z}$ and $p_t\in\mathcal{P}$, and sends $\Pi_t$ to the buyer without executing any configuration. 

The buyer then returns the acceptance decision $A_t\in\{0,1\}$, which is determined by buyer's willingness to pay $v_t$ which remains private from the system~\cite{shah2019semi}. If $A_t=0$, the round ends with reward $R_t=0$. If $A_t=1$, the system executes $z_t$ exactly once, obtains the result set $\widetilde{N}_k(\mathbf{q}_t,z_t)$, the measured latency $L_t$, and the cost $C_t$, returns the results and $L_t$ to the buyer, and receives satisfaction $S_t\in[0,1]$. The system records $A_t$ and $S_t$ as two separate marketplaces information. The reward in round $t$ is summarized as below.
\begin{equation}
R_t=A_tS_t(p_t-C_t).
\label{eq:round-reward}
\end{equation}

The pricing system is aimed to maximize the expected cumulative reward without incurring more cumulative regret~\cite{auer2002finite,
cheng2026trading} or end-to-end latency.
% The pricing system aims to maximize the expected cumulative reward without incurring more cumulative regret or end-to-end latency. 
In the objective, $\mathbb{E}_{\pi}$ is the expectation under the distribution induced by $\pi$. 
\begin{equation}
\max_{\pi}\ \mathbb{E}_{\pi}\left[\sum_{t=1}^{T}R_t\right].
\label{eq:objective}
\end{equation}

\section{PRISM overview}
\label{sec:prism-overview}
As shown in Fig.~\ref{fig:prism-overview}, PRISM contains the \textbf{profiling module} for offline profiling measurable system-side information, the \textbf{marketplace module} for online learning marketplace information, and the \textbf{dynamic pricing module} for dynamically selecting the configuration-price plan for each query.

\textbf{\textit{(1) Profiling module (Section~\ref{sec:profiling}).}}
The profiling module profiles system-side information that can be measured offline. Before online pricing begins, PRISM evaluates every candidate retrieval configuration and builds a latency table and a recall table indexed by query difficulty~\cite{aumuller2020ann,yang2021tao}. 
Then it derives computational cost from profiled latency with a cost formula.
These tables allow PRISM to compare unused candidate configurations through lookup operations instead of actual retrievals.

% 画像模型记录可以离线测量的系统信息。在在线定价开始前，PRISM 会评估每个候选检索配置，并建立延迟表和按查询难度索引的召回表。系统通过成本公式将画像延迟换算为计算成本。这些画像表使 PRISM 可以通过查表比较尚未使用的候选配置，而不需要执行真实检索。

% The Profiling Model supplies estimates only and does not change the order of the buyer interaction. PRISM executes no candidate configuration while preparing an offer. After the buyer accepts the selected plan, the system executes exactly that configuration once. This design keeps online comparison inexpensive and avoids retrieval work for rejected offers or unused alternatives.

% 画像模型只提供估计，不会改变买方交互的顺序。PRISM 在准备报价时不会执行任何候选配置。买方接受选定方案后，系统才会执行且只执行一次对应的配置。这种设计降低了在线比较的成本，也避免为被拒绝的报价或未选中的方案执行检索。

\textbf{\textit{(2) Marketplace module (Section~\ref{sec:marketplace-model}).}}
% change：市场模型用于学习必须在在线交互中获取的信息，包含接受模型和满意度模型两个子模型。
The marketplace module learns marketplace information that must measured online. 
Its Acceptance Model uses both accepted and rejected feedback to recover the buyer's willingness-to-pay distribution~\cite{shah2019semi}. Its Satisfaction Model uses buyer's satisfaction feedback to estimate buyer sensitivity to retrieval quality and measured latency~\cite{yi2014beyond}. 
% The first model receives feedback before retrieval, whereas the second receives feedback only after retrieval.

% 市场模型学习无法提前完整收集的信息。接受模型同时使用被接受和被拒绝的报价来恢复支付意愿分布。满意度模型使用已完成交易的反馈，估计买方对检索质量和实测延迟的敏感程度。前一个模型在检索前收到反馈，后一个模型只能在检索完成后收到反馈。

% Together, the two online models describe different stages of the same transaction. The Acceptance Model explains whether the buyer purchases the offered plan. If the buyer accepts, the Satisfaction Model explains how the buyer evaluates the resulting service. Keeping these signals separate allows each model to use only information that is actually observable at its stage.

% 两个在线模型共同描述同一笔交易的不同阶段。接受模型解释买方是否购买给出的方案。如果买方接受，满意度模型会进一步解释买方如何评价最终服务。将两种反馈分开建模，可以保证每个模型只使用其所在阶段实际能够观测的信息。

\textbf{\textit{(3) Dynamic pricing module (Section~\ref{sec:dynamic-pricing}).}}
The dynamic pricing module combines profiling system information with the learned marketplace information. For each arriving query, PRISM evaluates candidate retrieval intensities by profiling lookup to construct feasible pricing plans set. It then estimates the expected reward of every feasible plan under the learned marketplace information and selects one plan through its exploration or exploitation policy~\cite{auer2002finite,koren2017bandits,
cheng2026trading}. Then it interacts with buyers and executes retrieval, updating marketplace models based on buyers different feedback.

\section{Profiling module}
\label{sec:profiling}

By profiling extensive retrieval traces offline, the profiling module measures the recall and latency of each retrieval configuration and estimates its computational cost. A retrieval trace is one offline search of a sampled query under a candidate configuration $z_i\in\mathcal{Z}$. PRISM collects such traces for every candidate configuration before online pricing begins and stores the resulting estimates in lookup tables. 
% The dynamic pricing module can then compare candidate plans by table lookup. 
Section~\ref{sec:offline-measurement} explains how the traces are collected and how recall and latency are measured from them. Section~\ref{sec:profile-table} explains how computational cost is estimated from the measured latency and how the tables are organized.

% 画像模型在在线定价开始前测量每个候选检索配置 $z_i\in\mathcal{Z}$ 的系统行为，并将得到的估计存入画像表。动态定价模型可以使用这些画像表比较候选方案，而不需要为每个未使用的检索强度执行真实检索。第~\ref{sec:offline-measurement}~节介绍离线测量过程，第~\ref{sec:profile-table}~节介绍 PRISM 如何计算成本并组织画像表。

\subsection{Offline measurement}
\label{sec:offline-measurement}

Offline measurement builds an extensive set of retrieval traces and then reads latency and recall from those traces. PRISM draws a fixed query set from the dataset with a fixed random seed and executes every query in that set under every candidate configuration $z_i\in\mathcal{Z}$. 
% The same queries are used for all configurations, so the traces differ because the configurations differ.
% The same sampled workload is used across configurations so that their profiles are directly comparable.

% 离线测量在可控且可复现的条件下估计延迟和召回。PRISM 使用固定的随机种子从数据集中抽取一组固定查询，并评估每个候选配置 $z_i\in\mathcal{Z}$。所有配置使用相同的抽样负载，因此它们的画像可以直接比较。

Latency is measured from the search times recorded in the traces. For each configuration, PRISM first runs several warm-up queries and leaves them out of the profile. It then takes the median wall-clock search time of the remaining traces as the latency of that configuration.
% 在测量延迟时，PRISM 首先运行若干预热查询，以减小冷启动的影响。随后，系统记录每条保留查询的实际检索时间，并将中位数作为配置 $z_i$ 的延迟画像。
\begin{equation}
\widehat{L}(z_i)=\operatorname{median}\left\{
\ell(z_i,\mathbf{q})\mid \mathbf{q}\in Q_{\mathrm{meas}}
\right\},
\label{eq:profile-latency}
\end{equation}
where $Q_{\mathrm{meas}}$ is the sampled query set that remains after warm-up, and $\ell(z_i,\mathbf{q})$ is the wall-clock latency recorded for query $\mathbf{q}$ under configuration $z_i$.  
% The default profiling script uses $20$ warm-up queries and reports the median over the remaining queries. The median reduces the influence of occasional timing spikes and provides one stable latency value for each configuration.

% 其中，$Q_{\mathrm{meas}}$ 表示预热后保留的抽样查询集合，$\ell(z_i,\mathbf{q})$ 表示查询 $\mathbf{q}$ 在配置 $z_i$ 下测得的实际延迟。默认画像脚本使用 $20$ 条查询进行预热，并报告其余查询延迟的中位数。中位数可以减小偶发延迟波动的影响，并为每个配置提供一个稳定的延迟值。

Recall is measured from the neighbor sets recorded in the same traces. The same configuration can return different recall on queries of different difficulty. PRISM uses the difficulty estimator in Section~\ref{sec:difficulty} to assign a score $U(\mathbf{q})$ to each sampled query and places the corresponding trace in an easy, medium, or hard bucket. For every trace, recall is computed against the ground-truth neighbors. The recall of one configuration in one bucket is the average recall of the traces in that bucket.
% PRISM 使用每个候选配置执行每条抽样查询，并根据真实近邻计算召回。对于每一组配置和难度桶，系统会计算桶内查询召回的平均值。
\begin{equation}
\widetilde{Q}(z_i,d)=
\frac{1}{|Q_d|}
\sum_{\mathbf{q}\in Q_d}
\operatorname{Recall}(\mathbf{q},z_i),
\label{eq:profile-recall}
\end{equation}
where $d\in\{\mathrm{easy},\mathrm{medium},\mathrm{hard}\}$ and $Q_d$ contains the sampled queries placed in bucket $d$. 
% In the default setup, the easy, medium, and hard buckets use representative neighbor counts of $15$, $35$, and $75$, respectively. These values match the workload midpoints and align the profile table with the quality evaluated by the marketplace buyer.

% 其中，$b\in\{\mathrm{easy},\mathrm{medium},\mathrm{hard}\}$，$Q_b$ 包含被分配到难度桶 $b$ 的抽样查询。在默认设置中，简单、中等和困难难度桶分别使用 $15$、$35$ 和 $75$ 作为代表性的近邻数量。这些数值与负载区间的中点一致，使画像表中的质量定义与市场买方评价的质量保持一致。

% The offline procedure therefore produces one stable latency estimate for each configuration and one recall estimate for each configuration--difficulty pair. These measurements are completed before buyer interactions begin. They support online pricing but are not themselves online retrievals, and no buyer is charged or asked for feedback during profiling.

% 因此，离线过程会为每个配置生成一个稳定的延迟估计，并为每组配置和难度桶生成一个召回估计。这些测量会在买方交互开始前完成。它们为在线定价提供支持，但不属于在线检索过程，画像阶段也不会向买方收费或请求反馈。

\subsection{Profile table construction}
\label{sec:profile-table}

Profile table construction keeps the recall and latency measured from the traces and estimates the computational cost of each configuration. PRISM follows the latency-linear accounting used by prior work such as VTHB and maps the profiled wall-clock latency to platform cost as follows.
% PRISM 采用与 VTHB 等已有工作相似的延迟线性方法，将实际延迟换算为如下平台成本。
\begin{equation}
C_0(z)=c_0+c_1\cdot\widehat{L}(z)\cdot 1000,\quad
\widehat{C}(z,k_t)=C_0(z)\cdot
\left(1+0.1\cdot\frac{k_t}{100}\right).
\label{eq:cost}
\end{equation}
The parameter $c_0$ is a fixed overhead that does not depend on latency, and $c_1$ is the marginal cost per millisecond of retrieval time. The factor $1000$ converts seconds to milliseconds when $\widehat{L}(z)$ is stored in seconds. The second expression adjusts the base cost according to the requested result count $k_t$. This formula gives the pricing system a consistent cost estimate for every candidate plan.

% 参数 $c_0$ 表示与延迟无关的固定开销，$c_1$ 表示每毫秒检索时间的边际成本。当 $\widehat{L}(z)$ 以秒为单位存储时，因子 $1000$ 会将其换算为毫秒。第二个表达式根据请求的结果数量 $k_t$ 调整基础成本。这个公式为定价模型中的每个候选方案提供一致的成本估计。

For a query in difficulty bucket $d$, one lookup returns a profiled latency $\widehat{L}(z)$, an estimated cost $\widehat{C}(z,k_t)$, and a profiled recall $\widetilde{Q}(z,d)$. 
% PRISM computes $\widehat{C}$ from $\widehat{L}$ with Eq.~\eqref{eq:cost}, so the tables need only store latency and recall profiles. 
The dynamic pricing module uses this triple to build the feasible set and estimate expected reward before sending a pricing plan.

% 对于难度桶为 $b$ 的查询，一次查表会返回 $(\widehat{L}(z),\widehat{C}(z,k_t),\widetilde{Q}(z,b))$。PRISM 使用式~\eqref{eq:cost} 根据 $\widehat{L}$ 计算 $\widehat{C}$，因此画像表只需要存储延迟和召回画像。动态定价模型使用这个三元组构造可行集，并在发送报价之前估计期望收益。

% In summary, the profile tables replace online trial searches with inexpensive lookup operations during plan evaluation. They do not trigger retrieval when PRISM prepares or sends an offer. Only after the buyer accepts the selected plan does the online path execute the selected configuration once, which preserves the intended order of pricing, acceptance, retrieval, result delivery, and satisfaction feedback.

% 总的来说，在方案评估阶段，画像表使用成本较低的查表操作代替在线试探检索。PRISM 准备或发送报价时，画像表不会触发真实检索。只有当买方接受选定方案后，在线路径才会执行一次对应配置，从而保持定价、接受、检索、结果返回和满意度反馈的预定顺序。

\section{Marketplace module}
\label{sec:marketplace-model}

The marketplace module learns marketplace information from online interactions and provides the estimates needed to evaluate a candidate plan $(z_t,p_t)$. After the system offers a pricing plan based on the buyer's input $x_t$, the acceptance feedback $A_t\in\{0,1\}$ is determined by the buyer's private willingness to pay $v_t$, and the buyer accepts the plan only when $p_t\le v_t$. The buyer's sensitivity to latency and retrieval quality further determines the satisfaction $S_t$ after the buyer accepts the plan and receives the retrieval results. Section~\ref{sec:mkt-assumption} states our distributional assumptions about marketplace acceptance and satisfaction, and Sections~\ref{sec:accept-model} and~\ref{sec:sat-model} then present two models that learn these two quantities separately.

% 市场模型从在线交互中学习市场信息，并为候选方案 $(z_t,p_t)$ 的评估提供估计。系统根据买方输入 $x_t$ 给出定价方案后，接受决策 $A_t\in\{0,1\}$ 由买方私有的支付意愿 $v_t$ 决定，并且只有当 $p_t\le v_t$ 时买方才会接受。买方对延迟和检索质量的敏感程度进一步决定其接受方案并收到检索结果后的满意度 $S_t$。第~\ref{sec:mkt-assumption}~节首先介绍我们对私有支付意愿以及对延迟和质量敏感程度的分布假设，第~\ref{sec:accept-model}~节和第~\ref{sec:sat-model}~节随后分别介绍用于学习这两项信息的两个模型。

\subsection{Marketplace assumptions}
\label{sec:mkt-assumption}

Following the standard setting of pricing for heterogeneous buyers~\cite{dynamic-market}, we assume that every arriving buyer is drawn from an unknown mixed marketplace. 
In our market assumption, two types of marketplace information need to be learned. One is the acceptance feedback of the buyers, which is actually determined by the buyer's private willingness to pay. The other is the buyer's satisfaction feedback, which is determined by the buyer's sensitivity to the quality of retrieval results and the level of delay.

We model the relationship between the private willingness to pay $v_t$ and the public budget $b_t$ as follows to estimate acceptance information.
\begin{equation}
v_t=b_t\eta_t,\qquad \ln\eta_t\sim\mathcal{N}(\mu_\pi,\sigma_\pi^2),
\label{eq:wtp}
\end{equation}
where $\eta_t>0$ is a private ratio relative to the public budget. For example, $\eta_t=0.8$ means that the buyer is willing to pay at most $0.8b_t$ and may reject an offer even when its price is below $b_t$. The distribution parameters $(\mu_\pi,\sigma_\pi)$ depend on the latent buyer type. The buyer accepts the offered plan when $p_t\le v_t$ and rejects it otherwise.

% 我们将私有支付意愿 $v_t$ 与公开预算 $b_t$ 的关系建模为式~\eqref{eq:wtp}。其中，$\eta_t>0$ 是相对于公开预算的私有比例系数。例如，$\eta_t=0.8$ 表示买方最多愿意支付 $0.8b_t$，因此即使报价低于 $b_t$，买方仍然可能拒绝。分布参数 $(\mu_\pi,\sigma_\pi)$ 取决于隐藏的买方类型。当 $p_t\le v_t$ 时，买方接受定价方案，否则拒绝。

% The buyer's sensitivity to latency and retrieval quality directly affects satisfaction after the retrieval results are received. We model satisfaction $S_t=\sigma\bigl(U_t^{\mathrm{util}}\bigr)$ with four components, which are recent experience, price surplus, latency, and retrieval quality. Their sum forms the utility $U_t^{\mathrm{util}}$, and the logistic function $\sigma(\cdot)$ maps this utility to the observed satisfaction in $(0,1)$.

The buyer's sensitivity to latency and retrieval quality directly affects satisfaction after the retrieval results are received. We model satisfaction $S_t=\sigma\bigl(U_t^{\mathrm{util}}\bigr)$ with four components, which are public market sentiment, price surplus, latency, and retrieval quality. Let $M_t\in[0,1]$ denote the public market sentiment at the start of round $t$. The pricing system observes $M_t$ before it sends an offer. The sequence starts at $M_1=0.8$. After round $t$, it moves toward the realized satisfaction if the buyer accepts and toward zero if the buyer rejects,
\begin{equation}
M_{t+1}=(1-m)M_t+m S_t^{\mathrm{upd}},\qquad m=0.1,
\label{eq:sentiment}
\end{equation}
where $S_t^{\mathrm{upd}}=S_t$ when $A_t=1$ and $S_t^{\mathrm{upd}}=0$ when $A_t=0$. The utility below uses this pre-update value. The four components sum to $U_t^{\mathrm{util}}$, and the logistic function $\sigma(\cdot)$ maps this utility to the observed satisfaction in $(0,1)$.
\begin{equation}
U_t^{\mathrm{util}}
=
\underbrace{2(M_t-0.5)}_{\text{sentiment}}
+\underbrace{\alpha_p\frac{v_t-p_t}{v_t}}_{\text{price}}
+\underbrace{\alpha_L\frac{\mathrm{sla}_t-L_t}{\mathrm{sla}_t}}_{\text{latency}}
+\underbrace{\alpha_Q\frac{Q_t-\theta_Q}{1-\theta_Q}}_{\text{quality}}.
\label{eq:utility}
\end{equation}
The first term records recent experience, the second term measures how far the accepted price is below the private willingness to pay, and the last two terms measure whether latency and retrieval quality meet the buyer's expectations. 

\subsection{Acceptance model}
\label{sec:accept-model}

The Acceptance Model recovers the buyer's willingness to pay distribution from historical acceptances and rejections. It also estimates $\widehat{P}(A=1\mid b_t,p)$ for a proposed price $p$ and public budget $b_t$. 
% 接受模型根据历史接受和拒绝恢复支付意愿分布，并为候选价格 $p$ 和公开预算 $b_t$ 估计 $\widehat{P}(A=1\mid b_t,p)$。默认情况下，所有查询共享一组市场参数，因此定价不会依赖无法观测的买方类型标签。独立的分类型模型只作为评估基线。
After PRISM selects a pricing plan, the Acceptance Model records one sample whether the buyer accepts or rejects.
% PRISM 发送报价后，无论买方接受还是拒绝，都会记录一条样本。
\begin{equation}
x_A=\bigl(1,\ \ln(p/b_t)\bigr),\qquad y_A=A_t\in\{0,1\}.
\end{equation}
The first feature is an intercept, and the second is the log ratio between the offered price and the public budget. A higher price relative to $b_t$ produces a larger feature value. PRISM models the acceptance probability with a two-parameter probit model.
% 第一维特征是截距，第二维特征是报价与公开预算之比的对数。报价相对于 $b_t$ 越高，该特征的取值就越大。PRISM 使用包含两个参数的 probit 模型描述接受概率。
\begin{equation}
\widehat{P}(A=1\mid b_t,p)=\Phi\bigl(\beta_0+\beta_1\ln(p/b_t)\bigr),
\label{eq:accept}
\end{equation}
where $\Phi$ is the standard normal cumulative distribution function. Let $(\mu_0,\sigma_0)$ denote the mean prior parameters across the buyer distribution assumptions. The corresponding coefficient prior is
% 其中，$\Phi$ 是标准正态累积分布函数，线性预测值会被限制在 $[-20,20]$ 内。令 $(\mu_0,\sigma_0)$ 表示三个模拟买方类型的平均先验参数，则相应的系数先验为
\begin{equation}
\beta_{\mathrm{prior}}=\bigl(\mu_0/\sigma_0,\,-1/\sigma_0\bigr).
\label{eq:beta-prior}
\end{equation}
PRISM fits all historical samples with probit iteratively reweighted least squares and uses a ridge term $\lambda I$ to shrink $\beta=(\beta_0,\beta_1)$ toward $\beta_{\mathrm{prior}}$. At iteration $r$, the method sets $\eta_i=x_i^\top\beta$, $\mu_i=\Phi(\eta_i)$, and $\phi_i=\varphi(\eta_i)$. It then constructs  Eq.~\eqref{eq:rwls} to solve the resulting ridge-weighted least-squares problem. 
% PRISM 使用 probit 迭代加权最小二乘拟合全部历史样本，并使用岭项 $\lambda I$ 将 $\beta=(\beta_0,\beta_1)$ 向 $\beta_{\mathrm{prior}}$ 收缩，其中默认 $\lambda=1$。在第 $r$ 次迭代中，该方法令 $\eta_i=x_i^\top\beta$、$\mu_i=\Phi(\eta_i)$ 且 $\phi_i=\varphi(\eta_i)$，随后构造
\begin{equation}
\label{eq:rwls}
w_i=\frac{\phi_i^2}{\mu_i(1-\mu_i)},\qquad
z_i=\eta_i+\frac{y_i-\mu_i}{\phi_i},
\end{equation}
A new observation only marks the model as pending. The next request for $\beta$ triggers a fit over the current history, initialized from the previous coefficients. The algorithm performs at most $12$ iterations and stops when the largest coefficient change is below $10^{-8}$. 
% The procedure is therefore a deferred refit rather than a closed-form update for each sample, and its cost grows with the recorded history.

% 并求解相应的岭加权最小二乘问题。新观测到达时，系统只会将模型标记为等待更新。下一次需要使用 $\beta$ 时，系统才会基于当前全部历史重新拟合，并以上一次的系数作为初始值。算法最多执行 $12$ 次迭代，并在最大系数变化小于 $10^{-8}$ 时停止。因此，这个过程是延迟触发的重新拟合，而不是针对每条样本的闭式更新，其计算成本会随历史记录增长。

After fitting, Eq.~\eqref{eq:accept} directly provides the acceptance probability needed for pricing. When $\beta_1<0$, the model is consistent with $\ln\eta\sim\mathcal{N}(\mu,\sigma^2)$ and yields
% 拟合完成后，式~\eqref{eq:accept} 可以直接给出定价所需的接受概率。当 $\beta_1<0$ 时，该模型与 $\ln\eta\sim\mathcal{N}(\mu,\sigma^2)$ 一致，并得到
\begin{equation}
\sigma=-1/\beta_1,\qquad \mu=\beta_0\sigma.
\end{equation}
PRISM clips $\sigma$ to $[0.02,2]$. 
If $\beta_1\ge0$, the model returns to the prior $(\mu_0,\sigma_0)$. It also obtains the median willingness to pay as
% PRISM 将 $\sigma$ 限制在 $[0.02,2]$ 内。如果 $\beta_1\ge0$，模型就会退回先验 $(\mu_0,\sigma_0)$。模型还会计算如下中位支付意愿。
\begin{equation}
\tilde{v}=b_t\exp(-\beta_0/\beta_1).
\end{equation}

The implementation first clips $\tilde{v}/b_t$ to $[0.05,4]$ and then caps $\tilde{v}$ at $b_t$. The Satisfaction Model uses this value in its known price offset, and the dynamic pricing module uses the recovered distribution in its reward integral. 
% Each price point also maintains a Beta--Binomial shrinkage estimate with a pseudo-count of $8$ and a quantile of $0.25$. This auxiliary estimate is written only to diagnostic logs and does not affect the default offer.
% 实现首先将 $\tilde{v}/b_t$ 限制在 $[0.05,4]$ 内，再将 $\tilde{v}$ 的上限设为 $b_t$。满意度模型在已知价格偏移中使用这个数值，动态定价模型则在收益积分中使用恢复出的分布。每个价格点还会维护一个 Beta--Binomial 收缩估计，其伪计数为 $8$，分位数为 $0.25$。这个辅助估计只写入诊断日志，不会影响默认报价。
In summary, the Acceptance Model turns the buyer's acceptance feedback observed before retrieval into an interpretable willingness to pay distribution. 
% Both accepted and rejected offers are useful, and neither response requires PRISM to execute an unpurchased search. The recovered distribution then supports satisfaction estimation and dynamic pricing.

% 总的来说，接受模型将检索前观测到的二元反馈转换为可解释的支付意愿分布。接受和拒绝都能提供有用信息，而且两种反馈都不要求 PRISM 执行尚未购买的检索。恢复出的分布随后会支持满意度估计和动态定价。

\subsection{Satisfaction model}
\label{sec:sat-model}

The Satisfaction Model learns the buyer's satisfaction feedback about retrieval latency and quality. It receives a sample only when the buyer has accepted the selected pricing plan, PRISM has completed the actual retrieval, and the buyer has observed the retrieval results and measured latency. 
% The Acceptance Model already explains the purchase decision through willingness to pay, so this model does not relearn that decision. Instead, it focuses on the service experience after purchase.

% 满意度模型学习买方如何评价检索延迟和质量。只有当买方接受定价方案、PRISM 完成真实检索，并且买方已经看到结果和实测延迟后，该模型才会收到一条样本。接受模型已经通过支付意愿解释购买决策，因此满意度模型不会重复学习这个决策，而是专注于购买后的服务体验。

For a completed transaction, we set the feature vector as
% 对于一笔已经完成的交易，特征向量为
\begin{equation}
x_S=\bigl(1,\ \mathrm{sla}_t-L_t,\ \widetilde{Q}\bigr).
\end{equation}
The three entries are the intercept, the latency margin, and the recall estimate obtained from the profile table when the offer was prepared. A larger latency margin indicates that the measured latency $L_t$ is farther below the buyer's requirement. The model deliberately uses $\widetilde{Q}$ rather than a ground-truth recall that would be unavailable in normal online service.

% 三个分量依次表示截距、延迟余量，以及系统准备报价时从画像表中得到的召回估计。延迟余量越大，说明实测延迟 $L_t$ 越低于买方的要求。该模型有意使用 $\widetilde{Q}$，而不是使用正常在线服务中无法获得的真实召回。

PRISM does not regress $\mathrm{logit}(S_t)$ directly. It first removes the known recent-experience and price terms.
% PRISM 不会直接回归 $\mathrm{logit}(S_t)$，而是先减去已知的近期体验项和价格项。
\begin{equation}
\mathrm{offset}=2(M_t-0.5)+\alpha_p\frac{\tilde{v}-p}{\tilde{v}},\qquad
y=\mathrm{logit}(S_t)-\mathrm{offset}.
\label{eq:sat-offset}
\end{equation}
The price weight $\alpha_p$ is a value near the upper-middle of the pricing interval, and $\tilde{v}$ comes from the Acceptance Model. The residual $y$ is the part explained by latency and quality. When $S_t\le10^{-4}$ or $S_t\ge1-10^{-4}$, PRISM uses the logit at the corresponding boundary but retains the sample. A rejected plan never enters this model.

% 价格权重 $\alpha_p$ 固定为三个模拟买方类型的中位值 $7$，$\tilde{v}$ 来自接受模型。残差 $y$ 表示应由延迟和质量解释的部分。当 $S_t\le10^{-4}$ 或 $S_t\ge1-10^{-4}$ 时，PRISM 使用相应边界上的 logit 值，但仍然保留该样本。被拒绝的报价不会进入这个模型，因为对应轮次没有检索结果、实测延迟或服务后的满意度。

We also set the first $20$ rounds as a warm-up period in which completed-transaction features are stored in a buffer. At the end of warm-up, PRISM freezes the entries scales $s$ used the root mean square of its buffered column with a lower bound of $10^{-8}$. For $n$ completed transactions, each row of the design matrix $X$ is the scaled feature $x_{S,i}/s$ of one transaction, and each entry of the response vector $\mathbf{y}$ is the corresponding residual $y_i$. PRISM performs online ridge regression by accumulating $X^\top X$ and $X^\top\mathbf{y}$. The learned coefficient vector is
\begin{equation}
\beta_S=(\beta_0,\beta_L,\beta_Q),
\label{eq:beta-s}
\end{equation}
where $\beta_0$ is the intercept, $\beta_L$ is the sensitivity to the latency margin $\mathrm{sla}_t-L_t$, and $\beta_Q$ is the sensitivity to the profiled recall $\widetilde{Q}$.

% 前 $20$ 条查询构成预热期，在此期间，系统会将已完成交易的特征写入缓冲区。预热结束时，PRISM 固定各列的尺度 $s$。截距列的尺度为 $1$，其他列的尺度为对应缓冲列的均方根，并且下限为 $10^{-8}$。此后，PRISM 通过累积 $X^\top X$ 和 $X^\top y$，在 $x_S/s$ 上执行在线岭回归。

% The system maintains both global statistics and statistics for the unified marketplace information. Channel coefficients shrink toward the global coefficients with strength $\kappa=2$. If the global sample is too small, the model returns to the default slope prior $(0,10^{-3},4)$ and weakens the shrinkage. PRISM lower-bounds $\beta_L$ and $\beta_Q$ at $10^{-3}$ to prevent meaningless negative sensitivities. If $\widetilde{Q}$ has almost no variation or the global $\beta_Q$ is negative, the model changes the shrinkage target for $\beta_Q$ to the structural value $\alpha_Q/(1-\theta_Q)$ and increases the shrinkage strength.

% 系统同时维护全局统计和统一市场通道的统计。通道系数以强度 $\kappa=2$ 向全局系数收缩。如果全局样本过少，模型会退回默认斜率先验 $(0,10^{-3},4)$，并减弱收缩。PRISM 将 $\beta_L$ 和 $\beta_Q$ 的下限设为 $10^{-3}$，以避免没有意义的负敏感度。如果 $\widetilde{Q}$ 几乎没有变化，或者全局 $\beta_Q$ 为负，模型就会将 $\beta_Q$ 的收缩目标改为结构值 $\alpha_Q/(1-\theta_Q)$，并增强收缩。

The fitted model produces the point prediction
% 拟合后的模型产生如下单点预测。
\begin{equation}
\widehat{S}=\sigma\bigl((x_S/s)^\top\beta_S+\mathrm{offset}\bigr).
\end{equation}
The expected-reward integral does not use this point prediction directly. It uses only the part that excludes price,
% 期望收益积分不会直接使用这个单点预测，而只使用其中不含价格的部分。
\begin{equation}
\mathrm{base}=(x_S/s)^\top\beta_S+2(M_t-0.5).
\end{equation}
The integral then evaluates the price term separately at every willingness to pay node $v_i$. 
% 随后，积分会在每个支付意愿节点 $v_i$ 上分别计算价格项。因此，$\beta_L$ 主要解释延迟余量，$\beta_Q$ 主要解释画像表中的召回估计。与模拟买方效用相比，默认模型没有显式加入按延迟要求归一化的延迟项、按质量门槛归一化的质量项，以及 $k_t$ 和难度对门槛的调整。学习得到的系数会吸收这些敏感度，隐藏的买方类型不会进入默认定价参数。
In summary, the Satisfaction Model retains three interpretable coefficients for the intercept, latency sensitivity, and quality sensitivity. Together with the Acceptance Model, it gives the dynamic pricing module the market estimates required to evaluate a plan before deciding whether to execute it.

\section{Dynamic pricing module}
\label{sec:dynamic-pricing}

The dynamic pricing module combines the system information from profiling tables with the learned marketplace information to select one pricing plan for each query. The Module first evaluates query difficulty using a difficulty estimator, constructs feasible pricing plans, and estimates their expected reward. Then it balances exploration and exploitation, and interacts with buyers to update marketplace information.

% 本章说明动态定价模型如何结合画像表和市场估计，为每条查询做出一次定价决策。该模型先按照第~\ref{sec:difficulty}~节评估查询难度，再按照第~\ref{sec:feasible}~节构造可行的定价方案，并按照第~\ref{sec:reward-int}~节估计每个方案的期望收益。随后，模型按照第~\ref{sec:explore}~节在探索和利用之间做出选择，并完成第~\ref{sec:pricing-loop}~节所述的买方交互。

\subsection{Query difficulty estimator}
\label{sec:difficulty}

The purpose of the query difficulty estimator is to select an appropriate recall estimate before PRISM prepares a pricing plan. Each arriving query receives a score $U_t\in[0,1]$. 
% This score depends only on the query vector and the contract fields that are available before pricing. It does not use retrieval results, measured latency, or buyer feedback, because these observations become available only after later stages of the interaction.
% 难度评估的目的是在 PRISM 准备报价之前选择合适的召回估计。每条到达的查询都会得到一个分数 $U_t\in[0,1]$。这个分数只依赖定价前已经可用的查询向量和契约字段，不使用检索结果、实测延迟或买方反馈，因为这些信息只能在后续交互中获得。
PRISM constructs the following six-dimensional input from the current query.
% PRISM 根据当前查询构造如下六维输入。
\begin{equation}
x_U=\bigl(
r_{\|v\|},\;
d_{\mathrm{nn}},\;
f_{\mathrm{filter}},\;
k_{\mathrm{norm}},\;
s_{\mathrm{sla}},\;
1
\bigr).
\end{equation}
% The first feature is the normalized ratio between the query-vector norm and the mean norm of the reference set, given by $r_{\|v\|}=\min(\|v\|/\bar{\|v\|},3)/3$. The second feature is the nearest-neighbor distance to the first $1000$ vectors in the reference set, normalized by $\bar{\|v\|}$ and clipped to $[0,1]$. It describes the local sparsity around the query. The third feature is the filter complexity $\min(0.2\cdot|\mathrm{filter}|,0.6)$, which is zero when the query has no filter. The fourth feature is the normalized result count $k_{\mathrm{norm}}=\min(k_t/100,1)$. The fifth feature is the strictness of the latency requirement $s_{\mathrm{sla}}=1-\min(\mathrm{sla}_t/0.1,1)$, whose value increases as the requirement becomes tighter. The final feature is a constant bias of $1$. The reference set is a subset of the training data. By default, the system keeps the first $5000$ vectors and uses the first $1000$ of them for the nearest-neighbor feature.

% 第一项表示查询向量范数与参考集平均范数之比，其归一化形式为 $r_{\|v\|}=\min(\|v\|/\bar{\|v\|},3)/3$。第二项表示查询向量到参考集前 $1000$ 个向量的最近邻距离。系统使用 $\bar{\|v\|}$ 对该距离进行归一化，并将结果限制在 $[0,1]$ 内，以描述查询附近的局部稀疏程度。第三项表示过滤器复杂度 $\min(0.2\cdot|\mathrm{filter}|,0.6)$，查询没有过滤器时取值为零。第四项表示归一化后的结果数量 $k_{\mathrm{norm}}=\min(k_t/100,1)$。第五项表示延迟要求的严格程度 $s_{\mathrm{sla}}=1-\min(\mathrm{sla}_t/0.1,1)$，延迟要求越严格，该值就越大。最后一项是取值为 $1$ 的常数偏置。参考集来自训练数据的一个子集。系统默认保留前 $5000$ 个向量，并使用其中前 $1000$ 个向量计算最近邻特征。

The default estimator is a three-layer perceptron that is trained offline, with ReLU hidden layers and a linear output layer. The label is the absolute $\mathrm{recall}@z_s$ under a reference search intensity, where the default \textit{nprobe} or \textit{efSearch}. The network therefore learns how easily a query can be answered under a fixed, medium search intensity. 
% During online inference, PRISM clips the output to $[0,1]$ and uses it as $U_t$. Each dataset, such as SIFT1M or GIST1M, has its own trained weights so that the estimator does not transfer incompatible features across datasets.

% 默认估计器是一个离线训练的三层感知机。它的结构为 $6\to64\to64\to1$，隐藏层使用 ReLU，输出层使用线性函数。训练过程使用 Adam 最小化均方误差，并将模型导出为 ONNX，以便在 CPU 上执行推理。训练标签是在参考检索强度下测得的绝对 $\mathrm{recall}@32$，其中默认的 \texttt{nprobe} 或 \texttt{efSearch} 为 $32$。因此，该网络学习一条查询在固定的中等检索强度下有多容易得到正确结果。在线推理时，PRISM 将输出限制在 $[0,1]$ 内，并将其作为 $U_t$。SIFT1M 和 GIST1M 等数据集分别训练和保存各自的模型权重，从而避免在不同数据集之间使用不匹配的特征。

% If a startup sample shows that the scores have almost no spread, or if the configuration explicitly requests probe mode, PRISM falls back to the probe-based score $U_t=1-\mathrm{recall}@z_s$, for which a larger value indicates a harder query. 
Offline-calibrated quantile thresholds then map the active score to an easy, medium, or hard bucket. PRISM uses this bucket to obtain the recall estimate $\widetilde{Q}$ from the profile table. 
% This estimate becomes an input to the satisfaction model and the expected-reward calculation in Section~\ref{sec:reward-int}.

% 如果系统启动时的抽样结果表明 MLP 分数几乎没有差异，或者配置明确要求使用探测模式，PRISM 就会改用基于探测的分数 $U_t=1-\mathrm{recall}@32$，此时数值越大表示查询越难。随后，系统使用离线标定的分位数阈值，将当前使用的分数映射到简单、中等或困难难度桶。PRISM 根据该难度桶从画像表中取得召回估计 $\widetilde{Q}$。这个估计会作为满意度模型和第~\ref{sec:reward-int}~节期望收益计算的输入。

% The benchmark and deployment paths obtain the lookup bucket in different ways. In the market-v3 benchmark, the scenario specification writes the bucket directly to \texttt{query.difficulty\_bucket}. This design controls the mixture of easy, medium, and hard queries and improves reproducibility. The hot path still computes and times $U_t$ with the MLP or the fallback probe, but the default pricing policy uses the scenario-provided bucket. In deployment, the policy uses the bucket produced by the estimator. In both paths, difficulty evaluation supplies a profile-table key before pricing and never depends on information from a retrieval that has not yet been purchased.

% 基准实验和真实部署通过不同方式获得查表所需的难度桶。在 market-v3 基准实验中，场景配置会将难度桶直接写入 \texttt{query.difficulty\_bucket}。这种设计可以控制简单、中等和困难查询的混合比例，并提高实验的可复现性。系统仍然会在在线路径中使用 MLP 或备用探测方法计算 $U_t$ 并记录耗时，但默认定价策略会使用场景给定的难度桶。在真实部署中，定价策略使用估计器输出的难度桶。无论使用哪条路径，难度评估都只在定价前提供画像表的索引，不会依赖尚未购买的真实检索所产生的信息。

\subsection{Candidate pricing plans}
\label{sec:feasible}

The candidate set defines which service plans PRISM may offer to the buyer. Each plan $(z,p)$ combines one retrieval intensity $z$ with one price $p$. 
% The price grid contains eight evenly spaced points in $[2.5,10]$. The intensity grid follows the candidate configurations defined in Section~3. IVF-PQ uses $z\in\{8,16,32,64,128\}$ for \texttt{nprobe}, whereas HNSW uses $z\in\{16,32,64,128,256\}$ for \texttt{efSearch}. The implementation retains the field name \texttt{nprobe} for both indexes.
% 候选集合规定 PRISM 可以向买方提供哪些服务方案。每个方案 $(z,p)$ 将一个检索强度 $z$ 与一个价格 $p$ 组合起来。价格网格包含区间 $[2.5,10]$ 内的八个等距点，即 $2.5,3.571,\ldots,10$。强度网格采用第 3 章定义的候选配置。IVF-PQ 使用 $z\in\{8,16,32,64,128\}$ 表示 \texttt{nprobe}，HNSW 使用 $z\in\{16,32,64,128,256\}$ 表示 \texttt{efSearch}。实现对两种索引都保留了字段名 \texttt{nprobe}。
For query $t$, PRISM uses the profiled cost and the buyer's public budget to construct the feasible set
% 对于第 $t$ 条查询，PRISM 使用画像成本和买方公开预算构造如下可行集。
\begin{equation}
\mathcal{F}_t=\bigl\{(z,p):\ \widehat{C}(z,k_t)\le p\le b_t\bigr\}.
\label{eq:feasible}
\end{equation}
The latency requirement $\mathrm{sla}_t$ does not remove a plan from this set. Instead, it affects the predicted satisfaction and therefore the expected reward. PRISM does not send an offer when $\mathcal{F}_t$ is empty. Under the default parameters, $\widehat{C}$ is usually much smaller than $p$, so the public budget $b_t$ is normally the active constraint. The resulting feasible set contains only plans that can cover their estimated cost and respect the price visible to the buyer.

% 延迟要求 $\mathrm{sla}_t$ 不会直接从可行集中删除方案。它会影响预测满意度，并进一步影响期望收益。当 $\mathcal{F}_t$ 为空时，PRISM 不会发送报价。在默认参数下，$\widehat{C}$ 通常远小于 $p$，因此公开预算 $b_t$ 通常是实际起作用的约束。最终得到的可行集只包含能够覆盖估计成本并且价格不超过买方公开预算的方案。

\subsection{Expected reward estimation}
\label{sec:reward-int}

Expected reward estimation ranks the feasible plans before any actual retrieval is executed. For each intensity $z$, PRISM obtains $(\widehat{L},\widehat{C},\widetilde{Q})$ from the profile tables once, and all candidate prices paired with that intensity reuse the same values. PRISM does not multiply an independent acceptance estimate, an independent satisfaction estimate, and a margin estimate. Acceptance and satisfaction are both influenced by the same private willingness to pay. A buyer with a higher willingness to pay is more likely to accept an offer and is also more likely to consider the accepted price favorable.

% 期望收益估计会在执行任何真实检索之前对可行方案进行排序。对于每个检索强度 $z$，PRISM 只从画像表中读取一次 $(\widehat{L},\widehat{C},\widetilde{Q})$，与该强度组合的所有候选价格都会复用这些数值。PRISM 不会把相互独立的接受概率、满意度和利润估计直接相乘。接受决策和满意度都受到同一个私有支付意愿的影响。支付意愿更高的买方不仅更可能接受报价，也更可能认为成交价格合算。

PRISM therefore integrates the transaction value over the willingness to pay distribution learned by the marketplace module.
% 因此，PRISM 会在市场模型学到的支付意愿分布上，对交易价值进行积分。
\begin{equation}
\widehat{R}(z,p)=(p-\widehat{C})\cdot\mathbb{E}_{\eta}\Bigl[
\mathbf{1}\{p\le b_t\eta\}\cdot
\sigma\Bigl(\mathrm{base}(z)+\alpha_p\frac{b_t\eta-p}{b_t\eta}\Bigr)\Bigr]
\label{eq:reward-int}
\end{equation}
% where
% \begin{equation}
% \ln\eta\sim\mathcal{N}(\mu,\sigma^2).
% \label{eq:reward-int}
% \end{equation}
Here, $\mathrm{base}(z)=(x_S/s)^\top\beta_S+2(M_t-0.5)$ is the part of the satisfaction model that excludes the price term. The price weight $\alpha_p$ is fixed at $7$. PRISM approximates the expectation with $32$ equally weighted normal quantile nodes. It sets $z_i=\Phi^{-1}((i+0.5)/32)$ and $v_i=b_t\exp(\mu+\sigma z_i)$ for $i=0,\ldots,31$. At node $v_i$, the satisfaction contribution is $\sigma(\mathrm{base}+\alpha_p(v_i-p)/v_i)$ when $p\le v_i$ and zero otherwise. The expected reward is also set to zero when $p\le\widehat{C}$.

% 其中，$\mathrm{base}(z)=(x_S/s)^\top\beta_S+2(M_t-0.5)$ 表示满意度模型中不含价格项的部分。价格权重 $\alpha_p$ 固定为 $7$，它是三个模拟买方类型的中位值。PRISM 使用 $32$ 个等权的正态分位点近似该期望。对于 $i=0,\ldots,31$，系统令 $z_i=\Phi^{-1}((i+0.5)/32)$，并令 $v_i=b_t\exp(\mu+\sigma z_i)$。在节点 $v_i$ 上，如果 $p\le v_i$，满意度贡献为 $\sigma(\mathrm{base}+\alpha_p(v_i-p)/v_i)$，否则贡献为零。当 $p\le\widehat{C}$ 时，系统同样将该方案的期望收益设为零。

This integral assigns margin and satisfaction only to nodes at which the buyer would accept the offer. A higher price increases the margin but decreases both the probability of acceptance and the buyer's price surplus. The single expectation captures these effects without assuming that acceptance and satisfaction are independent. During exploitation, PRISM selects the plan with the largest $\widehat{R}$. If several plans tie, it prefers the higher price and then the intensity that appears earlier in the configuration table.

% 该积分只会在买方愿意接受报价的节点上计入利润和满意度。更高的价格会增加单笔利润，但也会降低买方接受报价的可能性和价格剩余。这个统一的期望在不假设接受与满意度相互独立的情况下同时描述了这些影响。在利用阶段，PRISM 选择 $\widehat{R}$ 最大的方案。如果多个方案并列，系统会先选择价格更高的方案，再选择配置表中位置更靠前的检索强度。

\subsection{Exploration and exploitation}
\label{sec:explore}

Before sending an offer, PRISM decides whether the current round should exploit the learned model or explore the market. Exploitation aims to improve the current expected reward and therefore chooses the feasible plan with the largest value from Eq.~\eqref{eq:reward-int}. Exploration aims to improve future estimates and may choose a price that is informative even when it is not currently optimal.

% 在发送报价之前，PRISM 会决定当前轮次应该利用已有模型还是探索市场。利用的目标是提高当前轮次的期望收益，因此系统会选择式~\eqref{eq:reward-int} 取值最大的可行方案。探索的目标是改进后续轮次的估计，因此系统可能选择一个信息量较大但当前并非最优的价格。

Exploration changes only the price and does not probe alternative retrieval intensities. The buyer's acceptance or rejection updates the willingness-to-pay distribution without requiring a retrieval. Latency and recall under different intensities have already been measured by the profiling module, so PRISM does not execute extra searches to explore those system-side quantities. This separation allows rejected exploratory offers to provide market information without incurring retrieval cost.
% 探索只调整价格，不会通过执行检索来尝试其他检索强度。买方的接受或拒绝可以更新支付意愿分布，而且这个更新不需要执行检索。不同检索强度下的延迟和召回已经由画像模型离线测量，因此 PRISM 不会为了探索这些系统信息而执行额外检索。这种分工使被拒绝的探索报价也能提供市场信息，同时不会产生检索成本。
% The exploration schedule depends on the number $t$ of completed pricing decisions. PRISM explores during the first $20$ rounds, or while the satisfaction-feature scale has not yet been frozen, to warm up the acceptance model. Afterward, it explores with probability $\varepsilon_t$ and exploits with probability $1-\varepsilon_t$, where
% 探索计划取决于已经完成的定价决策数量 $t$。在前 $20$ 轮中，或者在满意度特征尺度尚未固定时，PRISM 会进行探索，以便完成接受模型的预热。此后，系统以概率 $\varepsilon_t$ 进行探索，并以概率 $1-\varepsilon_t$ 进行利用，其中
\begin{equation}
\varepsilon_t=0.05\cdot\sqrt{20/t}.
\label{eq:eps-cal}
\end{equation}
As $t$ increases, $\varepsilon_t$ decreases and the policy increasingly favors exploitation. If the cumulative exploration rate falls below $1.2\%$ after $t>50$, PRISM raises $\varepsilon_t$ to $0.012$ so that informative market feedback does not disappear.

% 随着 $t$ 增加，$\varepsilon_t$ 会逐渐减小，策略也会越来越偏向利用。如果在 $t>50$ 后累计探索比例低于 $1.2\%$，PRISM 会将 $\varepsilon_t$ 提高到 $0.012$，以免有用的市场反馈完全中断。

During exploration, PRISM first keeps candidate prices whose relative difference from the current median willingness to pay $\tilde{v}$ is at most $80\%$. If this filter removes every price, the policy returns to the full feasible set. It then selects the price that is most informative for the acceptance model while assigning a smaller weight to information for the satisfaction model. This rule concentrates exploration near prices at which the acceptance decision is uncertain, which improves calibration with fewer rounds.

\section{Evaluation}

% This section evaluates PRISM in a vector-retrieval marketplace. Section~\ref{sec:eval-setup} describes the baseline strategies, evaluation workloads, evaluation metrics, and evaluation methodology. Sections~\ref{sec:eval-scenario-perf}, \ref{sec:eval-compare}, and~\ref{sec:eval-ablation} then report PRISM performance, representative strategies comparisons, and ablation results.

% 本章在向量检索市场中评估 PRISM。第~\ref{sec:eval-setup}~节介绍评估指标、统一设置、实验场景、对比方法和消融方法。第~\ref{sec:eval-scenario-perf}~节、第~\ref{sec:eval-compare}~节和第~\ref{sec:eval-ablation}~节分别报告场景表现、代表性方法对比和消融结果。

% This section conducts an extensive evaluation of PRISM against
% the state-of-the-art strategies on five real-world datasets using IVF-PQ and HNSW. 
% All experiments run on a server equipped with two 2.0 GHz Intel Xeon Gold 6330 processors, 56 physical cores, 112 logical cores, and 503 GiB of memory. The server runs
% Ubuntu 20.04. All implementations are compiled with GCC 9.4.0.
% All reported query experiments use 28 logical cores with hyper
% threading enabled.

This section evaluates PRISM on five real-world datasets with both IVF-PQ and HNSW, and compares it with state-of-the-art strategy VTHB and its six heuristic strategies.
% Section~\ref{sec:eval-setup} describes the workloads, metrics, and comparison protocol.
% Section~\ref{sec:eval-compare} reports how PRISM behaves across marketplace scenarios and how the complete strategies compare end to end.
% Section~\ref{sec:eval-ablation} isolates the effects of offline profiling and satisfaction feedback.
All experiments run on a server equipped with two 2.0 GHz Intel Xeon Gold 6330 processors, 56 physical cores, 112 logical cores, and 503 GiB of memory.
The server runs Ubuntu 20.04, and all implementations are compiled with GCC 9.4.0.
Each reported query experiment uses 28 logical cores with hyper-threading enabled.
Every number is the mean over three random seeds, $\{10,42,123\}$, after $T=10^{4}$ rounds.

\subsection{Experiment setup}
\label{sec:eval-setup}
%evaluation metric
%1. reward
%2. regret
%3. e2elatency

\subsubsection{Evaluation workloads}

\underline{\textbf{\textit{ Datasets.}}}
% We evaluate PRISM on five real-world datasets. SIFT1M, Deep1M, and GIST1M represent image retrieval, while GloVe1.2M and MSong1M contain word and audio embeddings, respectively. 
% As shown in Table x, the datasets contain 0.48–9.99 million base vectors with 96–1,024 dimensions and cover L2, angular, and cosine distances. 
We use five datasets that cover image, word, and audio embeddings. SIFT1M~\cite{jegou2010product}, Deep1M~\cite{babenko2016efficient}, and GIST1M~\cite{jegou2010product,oliva2001modeling} contain image vectors with 128, 96, and 960 dimensions, respectively. GloVe1.2M~\cite{pennington2014glove} contains 100-dimensional word embeddings, and MSONG~\cite{bertin2011million} contains 420-dimensional audio embeddings. Every dataset is evaluated with both HNSW and IVF-PQ under the L2 distance used by the experimental configurations.

% \begin{table}[h]
% \centering
% \caption{Evaluation workloads.}
% \label{tab:eval-scenarios}
% \small
% \begin{tabular}{@{}llp{0.52\linewidth}@{}}
% \toprule
% ID & Focus & Description \\
% \midrule
% \texttt{s1} & Bargain & Homogeneous bargain buyers with medium difficulty \\
% \texttt{s2} & Fair & Homogeneous fair buyers with medium difficulty \\
% \texttt{s3} & Premium & Homogeneous premium buyers with medium difficulty \\
% \texttt{s4} & Type mix & Three types buyer mix with mostly medium queries \\
% \texttt{s5} & Hard context & Same buyer mix with harder queries and tighter constraints \\
% \texttt{c1} & WTP mixture & \texttt{s4} arrivals with a lognormal-mixture WTP \\
% \texttt{c2} & WTP gamma & \texttt{s4} arrivals with a gamma WTP \\
% \texttt{v1} & VTHB paper & All buyers follow the same bimodal distribution \\
% \bottomrule
% \end{tabular}
% \end{table}
\begin{table}[t]
\centering
\caption{The details of evaluation workloads.}
\label{tab:eval-scenarios}
% \small
% \setlength{\tabcolsep}{4pt}
% \renewcommand{\arraystretch}{1.08}
\begin{tabular}{@{}lccc@{}}
\toprule
ID & Buyers & Context & Buyer distribution \\
\midrule
% \multicolumn{4}{@{}l}{\itshape Homogeneous buyers} \\
\texttt{s1} & Bargain & Medium & Lognormal \\
\texttt{s2} & Fair & Medium & Lognormal \\
\texttt{s3} & Premium & Medium & Lognormal \\
% \addlinespace
% \multicolumn{4}{@{}l}{\itshape Mixed buyers} \\
\texttt{s4} & Mixed & Mostly medium & Lognormal \\
\texttt{s5} & Mixed & Harder, tighter & Lognormal \\
% \addlinespace
% \multicolumn{4}{@{}l}{\itshape WTP misspecification} \\
\texttt{c1} & As \texttt{s4} & As \texttt{s4} & Lognormal mixture \\
\texttt{c2} & As \texttt{s4} & As \texttt{s4} & Gamma \\
% \addlinespace
% \multicolumn{4}{@{}l}{\itshape Baseline} \\
\texttt{v1} & Identical & VTHB paper & Bimodal \\
\bottomrule
\end{tabular}
\end{table}

\underline{\textbf{\textit{Marketplace scenarios design.}}} We design 8 workloads for evaluating PRISM and baseline strategies. All 8 workloads are summarized in Table~\ref{tab:eval-scenarios}.

Following the heterogeneous-buyer assumptions in work~\cite{dynamic-market}, we represent buyers with three types, namely bargain, fair, and premium buyers.
% Table~\ref{tab:persona} summarizes the two parameter groups that describe their willingness to pay and their sensitivity to latency and retrieval quality.
Bargain buyers have tighter budgets and the highest price sensitivity, while they accept a relatively broad range of retrieval quality. Fair buyers place the greatest weight on retrieval quality and are willing to pay for better results. Premium buyers have the strongest purchasing power and the lowest price sensitivity, but they also require the highest service quality.
These types are used only to generate workloads.
During pricing, PRISM cannot observe the buyer type and fits one unified model on the resulting feedback.

From these buyer types we construct eight workloads, \texttt{s1}--\texttt{s5}, \texttt{c1}--\texttt{c2} and \texttt{v1}.
Workloads \texttt{s1}--\texttt{s3} each contain one buyer type under medium query difficulty.
Workload \texttt{s4} mixes the three types in proportions with mostly medium queries, while workload \texttt{s5} keeps this mixture and uses harder queries together with tighter service constraints and budgets.
Workload \texttt{c1} and \texttt{c2} keep the arrivals of \texttt{s4}, but replace the private willingness-to-pay distribution with a two-component lognormal mixture and a gamma distribution, respectively.
% PRISM still assumes one lognormal distribution on \texttt{c1} and \texttt{c2}.
% The seven workloads therefore separate buyer type, query difficulty, service requirements, budget, and willingness-to-pay misspecification.
We also reconstruct the evaluation workload of the VTHB paper and denote it by \texttt{v1}. This workload assumes that every buyer is drawn from the same bimodal distribution.

\subsubsection{Evaluation methodology}
To our best knowledge, VTHB is the existing pricing strategy designed directly for vector retrieval.
Because its implementation is not publicly available, we reimplement VTHB and the six heuristic strategies used in its evaluation, namely STCF, RDCF, STP, RDP, LINP, and CONP.
The reimplementation follows the strategy descriptions and experimental protocol in that paper.
To ensure the fairness of the experiment, we test that the average reward of them under its own v1 workload could reach the results stated in the paper. 
These seven strategies serve as our baseline strategies in the end-to-end comparison.
We then evaluate all eight strategies under eight workloads on five datasets, using both HNSW and IVF-PQ index.
Each run uses the price range $[2.5,10]$ with eight equally spaced prices and a horizon of $T=10^{4}$.
HNSW uses five intensities with \texttt{efSearch} in $\{16,32,64,128,256\}$, and IVF-PQ uses five intensities with \texttt{nprobe} in $\{8,16,32,64,128\}$.
Each intensity is paired with a fixed rerank width.
We report three metrics for all experiments, including the average reward per-round, cumulative regret which is divided into configuration regret and pricing regret, and end-to-end pricing latency. The strategy price given later is the average of 10,000 rounds.

\subsubsection{Ablation methodology}
% The ablation study isolates the two main design choices of PRISM. The first choice uses offline profiles for system-side latency and recall. The second choice separates marketplace feedback into acceptance and satisfaction. 
% moreover, we set 2 ablation experiment for PRSIM and VTHB.The two groups of ablations reveal how offline profiles and separated feedback affect the complete PRISM and VTHB pipelines.
The ablation study isolates two design choices.
The first is the use of offline profiles for latency, recall, and derived cost.
The second is the use of satisfaction in addition to acceptance.
% We apply these changes separately to PRISM and VTHB so that each result can be traced to one design choice.
% \textbf{(1) PRISM ablations.}
We compare full PRISM, PRISM without offline profiles, and PRISM trained with acceptance feedback only.
These variants are denoted PRISM, PRISM-noprofile, and PRISM-acconly.

\subsubsection{Sensitivity methodology}
The sensitivity analysis changes the initial price weight $\alpha_p$ in the satisfaction offset.
The default value is $7$, near the upper-middle of the pricing interval, and the weight remains a fixed initial value.
We replace it by $3$, $5$, and $9$, and use the same value in the training offset and in the pricing score.
The comparison reruns PRISM on five datasets under both HNSW and IVF-PQ and under eight workloads.
Each setting uses seeds $10$, $42$, and $123$ and $10,000$ rounds.

\begin{figure}[t]
  \centering
\includegraphics[width=0.9\linewidth]{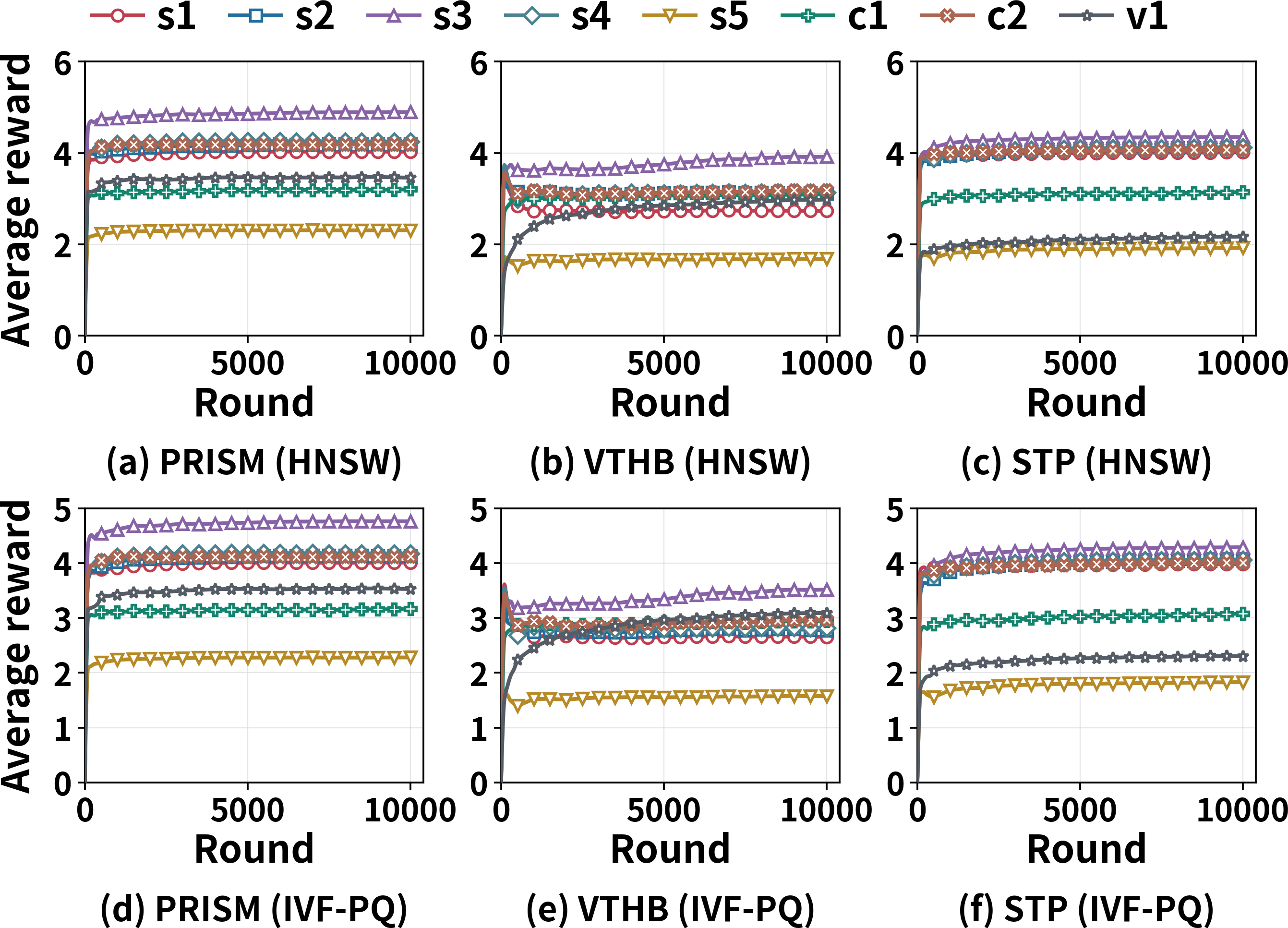}
  \caption{Average reward between PRISM, VTHB and STP under 8 workloads.}
  \label{fig:workload-reward}
\end{figure}

\subsection{Performance comparison}
%我们对8个策略在8个workload,5个数据集,两类索引进行了全量测试,并且分别统计了逐轮次reward,regret和latency. 处于篇幅限制,我们并不在论文正文中对全部的数据进行报告,只报告关键性能比较部分. 完整的实验结果将报告在附录和匿名代码仓库中.
% 在所有数据集的所有实验中,prism在累计收益和遗憾中均优于基线;在端到端延迟表现上,prism的延迟.....报告具体数据.

We evaluate eight strategies on eight workloads, five datasets, and both HNSW and IVF-PQ.
The strategies are PRISM, VTHB, STCF, RDCF, STP, RDP, LINP, and CONP.
The workloads are \texttt{s1}--\texttt{s5}, \texttt{c1}, \texttt{c2}, and \texttt{v1}.
Each experiment uses seeds 10, 42, and 123, runs for $10,000$ rounds, and records the average reward, cumulative regret, and pricing latency.
Pricing latency is the mean time from query arrival to the pricing decision and excludes retrieval. 
Because of the space limit, the main text reports the comparisons that determine the conclusion.
The complete per-round results are reported in the appendix and in the anonymous code repository.

We average all the eight workloads results for each dataset. As shown in Table~\ref{tab:dataset-change}, PRISM is compared with VTHB on each dataset with the average reward increased by 32.45\%-94.56\%, the cumulative regret decreased by 72.69\%-83.16\%, and the end-to-end pricing latency reduced by 26.53\%-42.42\%. 
\begin{table}[t]
\centering
\caption{PRISM's improvement over VTHB.}
\label{tab:dataset-change}
% \small
% \setlength{\tabcolsep}{6pt}
% \renewcommand{\arraystretch}{1.08}
\begin{tabular}{@{}cccc@{}}
\toprule
Dataset & Reward (\%) & Regret (\%) & Latency (\%) \\
\midrule
SIFT1M & + 32.45 & - 81.41 & - 40.09 \\
Deep1M & + 41.60 & - 83.16 & - 39.80 \\
GIST1M & + 94.56 & - 76.94 & - 26.53 \\
GloVe1.2M & + 62.78 & - 72.69 & - 42.42 \\
MSONG & + 57.67 & - 75.52 & - 40.92 \\
\bottomrule
\end{tabular}
\end{table}

Figure~\ref{fig:workload-reward} compares average reward between PRISM, VTHB and STP on SIFT1M under all eight workloads. The final average is the cumulative reward divided by the horizon \(T=10^{4}\). This figure separates the marketplace types. The reward gaps come from whether the posted price follows the buyer and whether the configuration holds recall. On SIFT1M with HNSW, the bargain workload \(\texttt{s1}\) already sits near STP's fixed price \(4.643\). PRISM posts \(4.85\), acceptance is \(0.89\) and \(0.86\), and the rewards are \(4.013\) and \(4.028\). On the premium workload \(\texttt{s3}\), PRISM raises the price to \(6.21\). Acceptance remains \(0.83\) and the reward rises to \(4.895\). STP stays at \(4.643\). Its acceptance is \(0.97\), but its reward is \(4.352\). VTHB ignores satisfaction, so its price stays at \(6.36\)–\(6.43\) from bargain to premium buyers. Bargain acceptance is \(0.49\) and the reward is \(2.731\). Premium buyers still accept it, at rate \(0.78\), and the reward is \(3.920\). A tight budget and a mismatched willingness to pay change the gap. On \(\texttt{s5}\), PRISM lowers the price to \(2.55\), acceptance is \(0.94\), and the reward is \(2.309\). STP and VTHB both remain at the budget price \(3.57\), with acceptance \(0.62\). On \(\texttt{c1}\), the two-component mixture lowers PRISM's own acceptance to \(0.70\). The rewards bunch up, at \(3.204\), \(3.145\), and \(3.094\). On \(\texttt{v1}\) the buyers support a higher price. PRISM posts \(7.43\)–\(9.45\), STP remains at \(5.0\), and on SIFT1M with HNSW the rewards are \(3.460\) and \(2.168\), respectively .

The later comparison uses three of these workloads. \(\texttt{s4}\) contains all three buyer types . \(\texttt{c2}\) keeps the arrivals of \(\texttt{s4}\) and changes only the buyer distribution to gamma. \(\texttt{v1}\) is the buyer distribution of the VTHB paper.

\subsubsection{Average reward comparison}

\begin{figure}[t]
  \centering
  \includegraphics[width=0.9\linewidth]{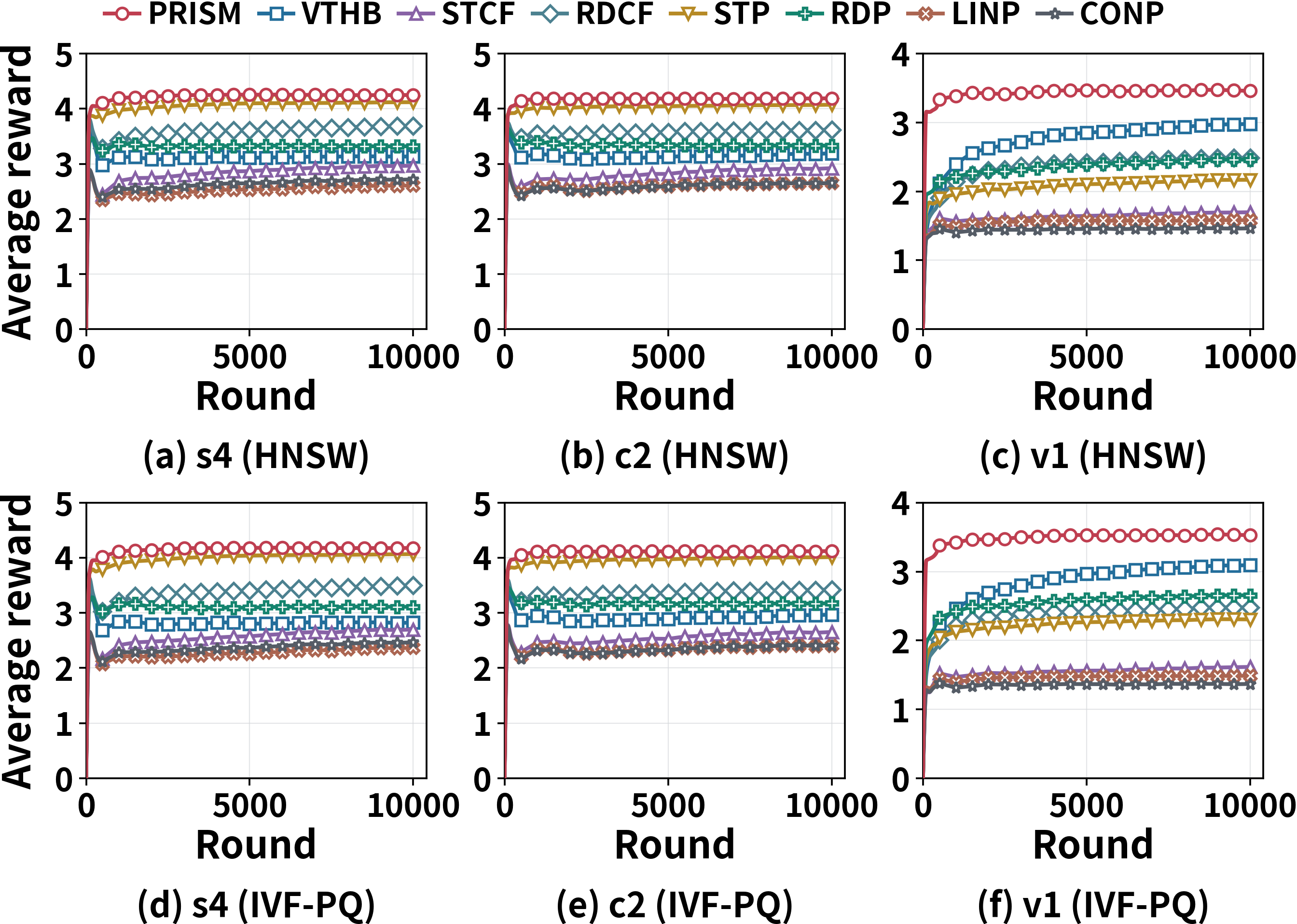}
  \caption{Average reward under s4/c2/v1 on SIFT1M.}
  \label{fig:compare-reward-sift1m}
\end{figure}
\begin{figure}[t]
  \centering
  \includegraphics[width=0.9\linewidth]{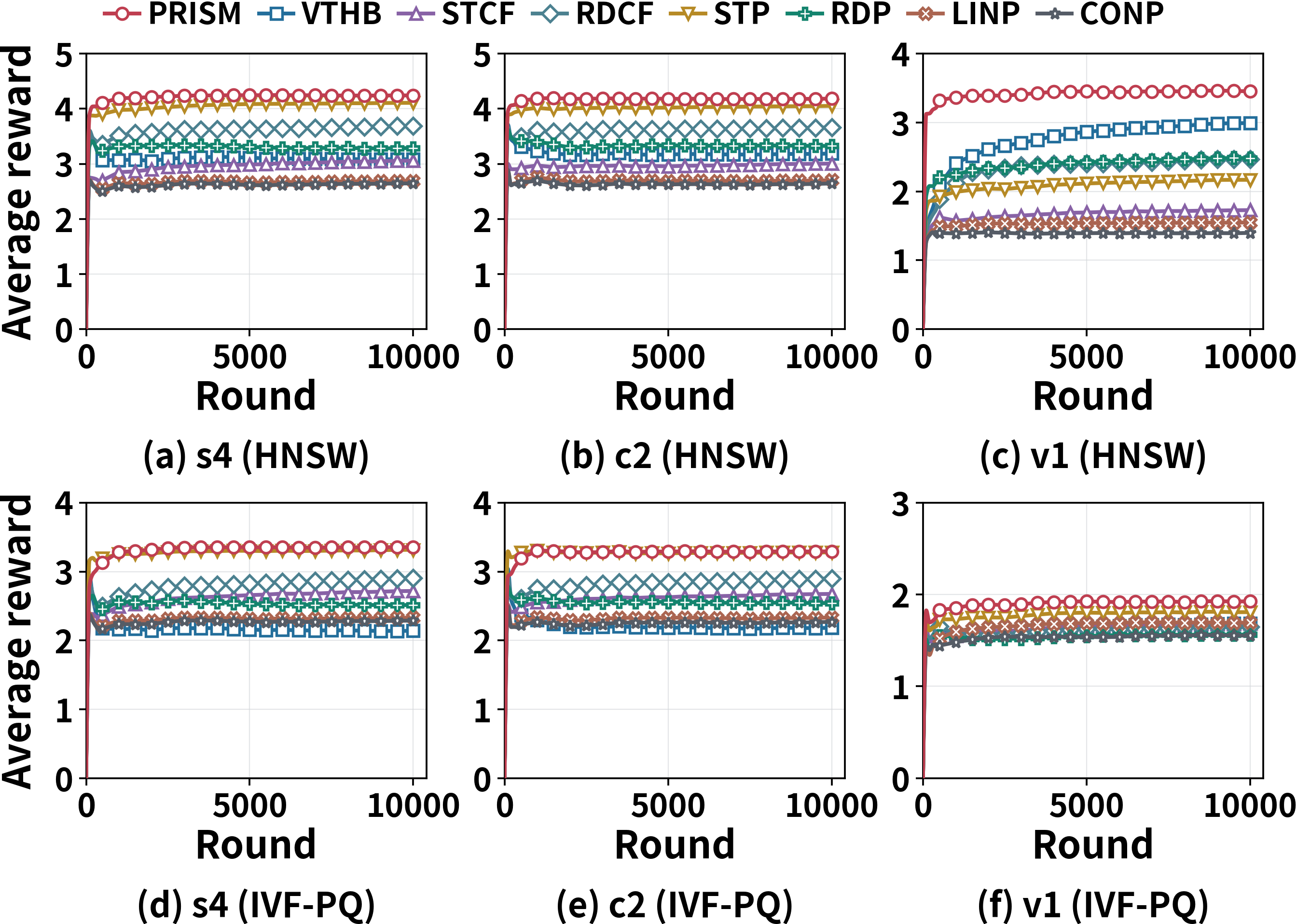}
  \caption{Average reward under s4/c2/v1 on DEEP1M.}
  \label{fig:compare-reward-deep}
\end{figure}
\begin{figure}[t]
  \centering
  \includegraphics[width=0.9\linewidth]{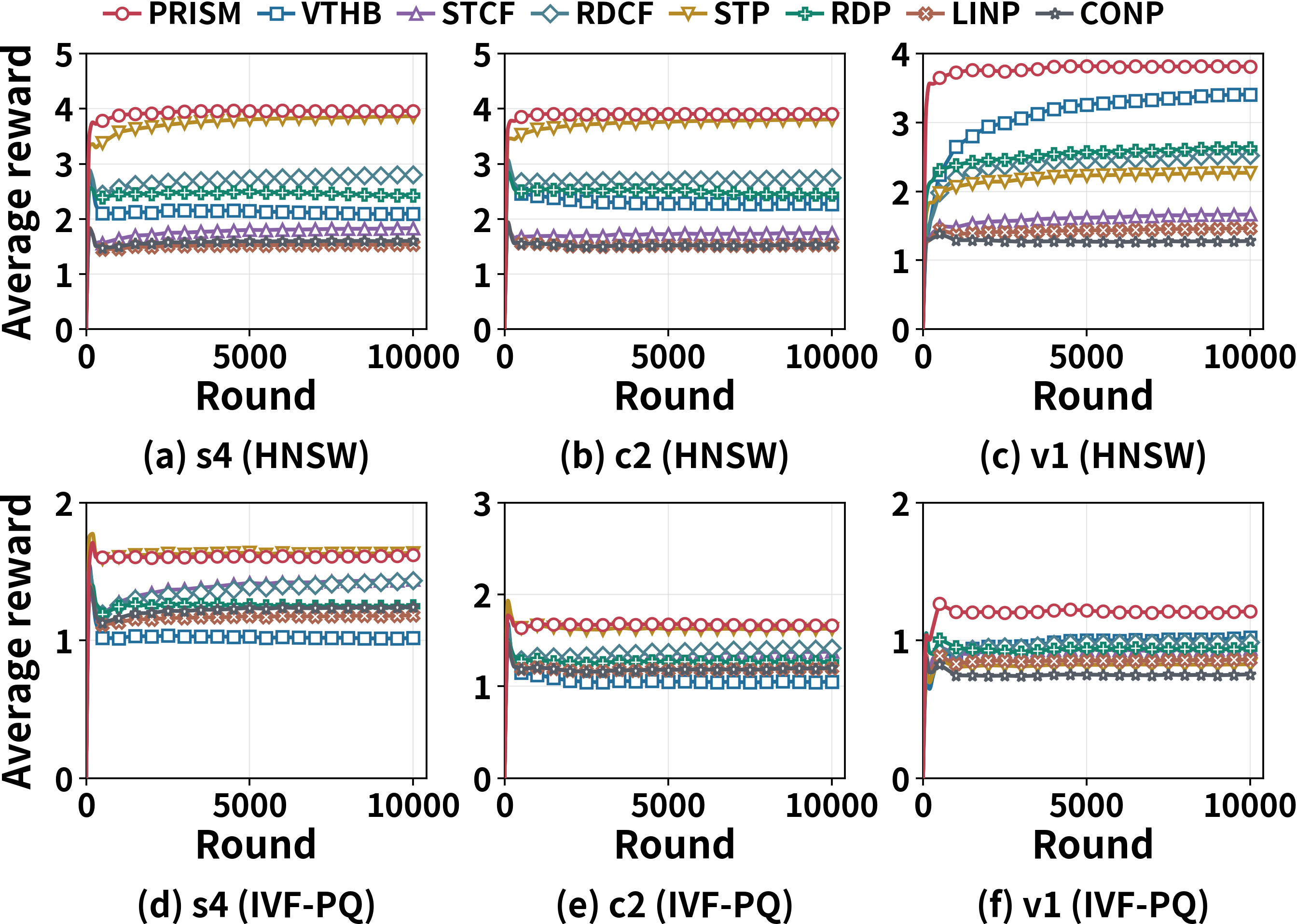}
  \caption{Average reward under s4/c2/v1 on GIST1M.}
  \label{fig:compare-reward-gist}
\end{figure}
\begin{figure}[t]
  \centering
  \includegraphics[width=0.9\linewidth]{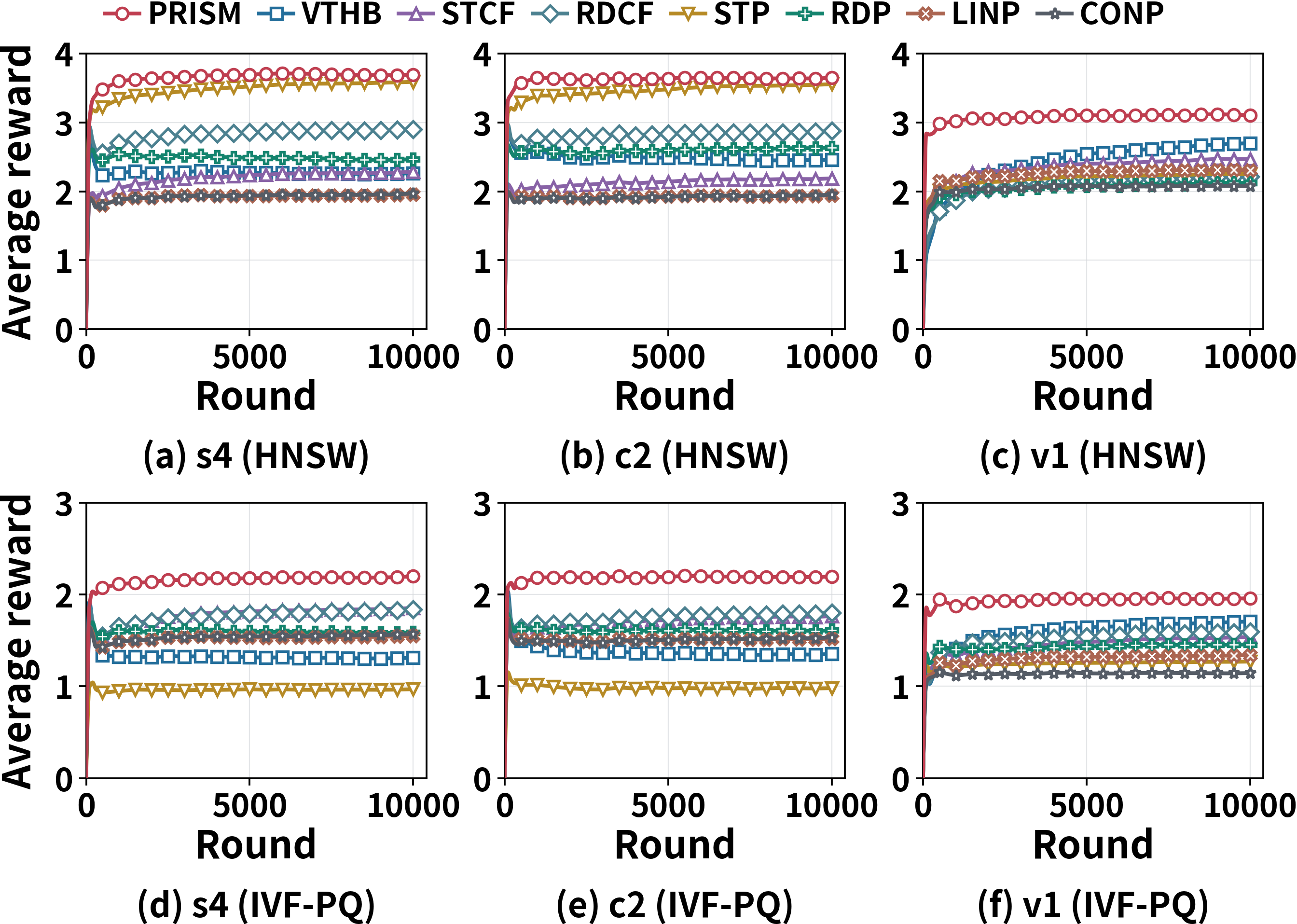}
  \caption{Average reward under s4/c2/v1 on GloVe1.2M.}
  \label{fig:compare-reward-glove}
\end{figure}
\begin{figure}[t]
  \centering
  \includegraphics[width=0.9\linewidth]{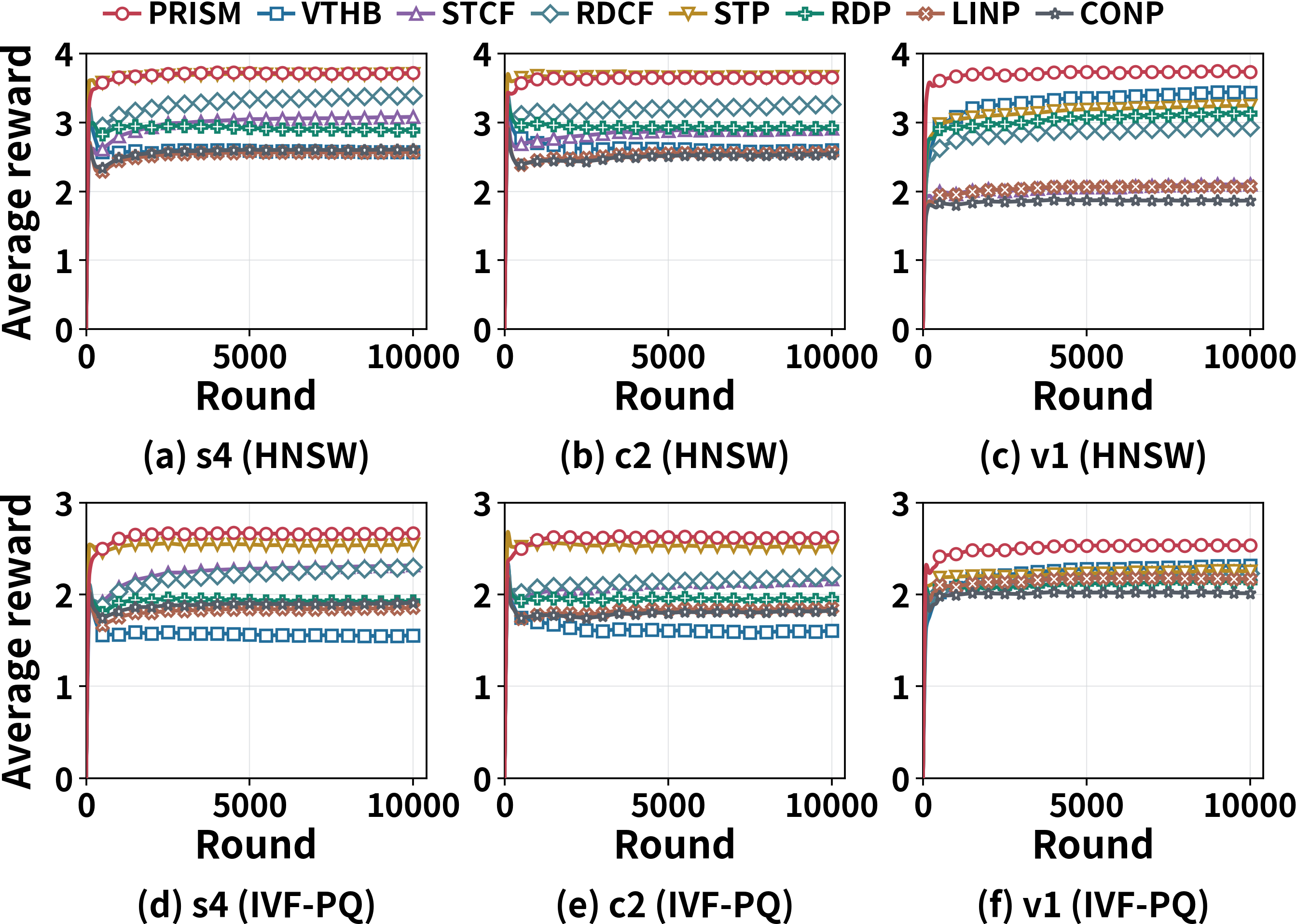}
  \caption{Average reward under s4/c2/v1 on MSONG.}
  \label{fig:compare-reward-msong}
\end{figure}

Figures~\ref{fig:compare-reward-sift1m} to~\ref{fig:compare-reward-msong} compare the eight strategies' average reward on five datasets under \texttt{s4}, \texttt{c2}, and \texttt{v1}, with HNSW and IVF-PQ shown together. 
% The reward gaps still come from whether the posted price follows the buyer and whether the configuration holds recall. 

On \(\texttt{s4}\) and \(\texttt{c2}\), STP posts \(4.643\), and PRISM posts \(4.94\)–\(5.31\) on HNSW. Both prices lie where buyers accept, at rates \(0.92\) and \(0.86\) on SIFT1M, so the rewards stay close, \(4.119\) and \(4.249\). VTHB ignores satisfaction on the marketplace workloads, so its price stays at \(6.36\) and its acceptance at \(0.61\) on every dataset. Its reward then follows the recall that configuration search can hold. On SIFT1M with HNSW that recall is \(0.90\) and the reward is \(3.135\). On GIST1M the recall falls to \(0.65\) and the reward to \(2.095\). RDCF learns a price near \(5.2\), but its configurations are random, so its SIFT1M recall is also \(0.90\). STCF locks the middle intensity and its recall falls further, to \(0.72\). 
Once the index cannot supply recall, changing the price no longer separates the strategies. GIST1M with IVF-PQ keeps recall within \(0.37\)–\(0.42\) on \(\texttt{s4}\), \(\texttt{c2}\), and \(\texttt{v1}\), and all eight strategies stay low. Deep1M with IVF-PQ keeps recall near \(0.67\) on \(\texttt{v1}\), and all eight fall into \(1.55\)–\(1.93\). GloVe1.2M with IVF-PQ is the exception on \(\texttt{s4}\) and \(\texttt{c2}\): STP's configuration search leaves recall at \(0.03\), so it does not stay near PRISM.

\subsubsection{Cumulative regret comparison}
\begin{figure}[t]
  \centering
\includegraphics[width=\linewidth]{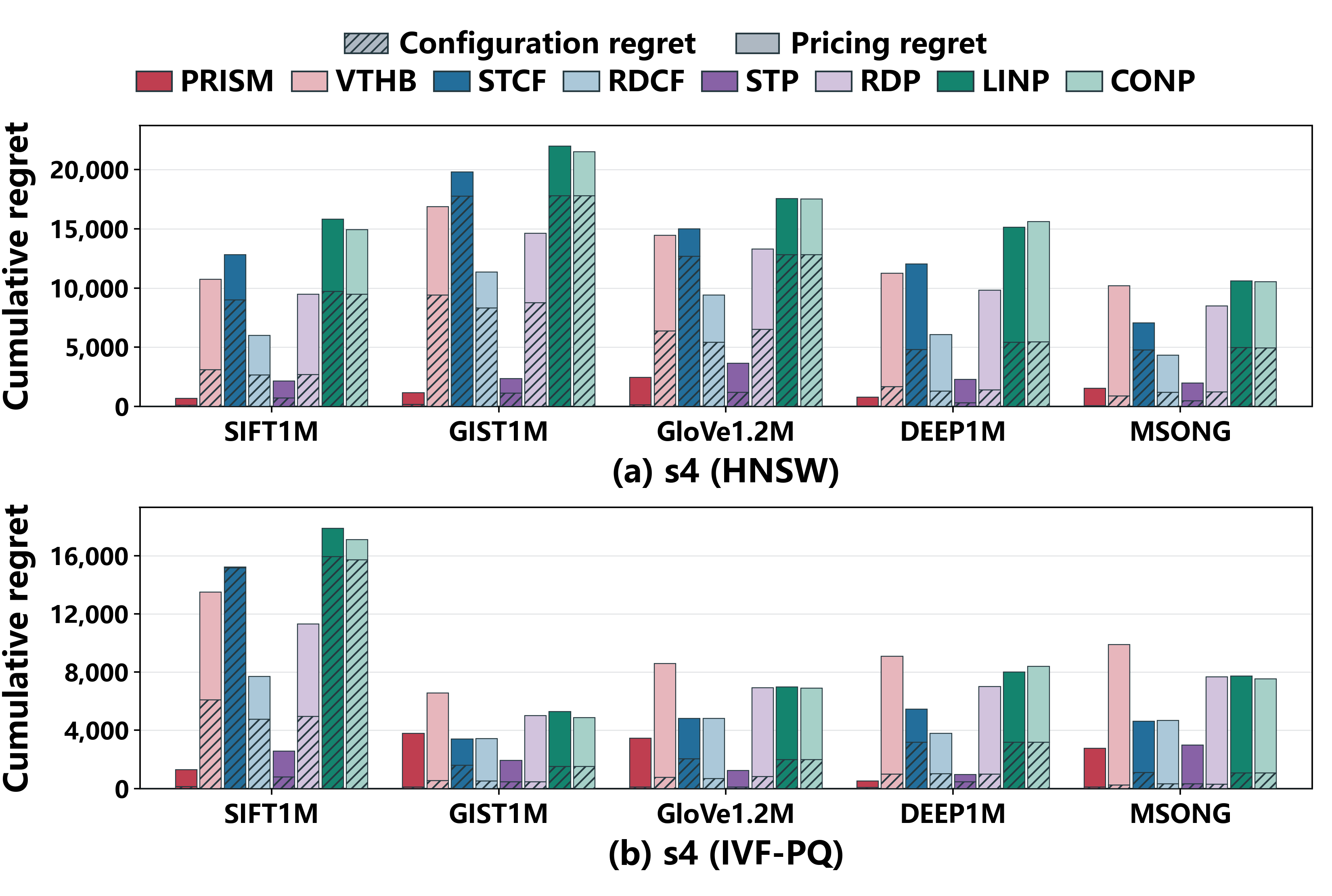}
  \caption{Cumulative regret under \texttt{s4} on five datasets.}
  \label{fig:compare-regret-s4}
\end{figure}
\begin{figure}[t]
  \centering
\includegraphics[width=\linewidth]{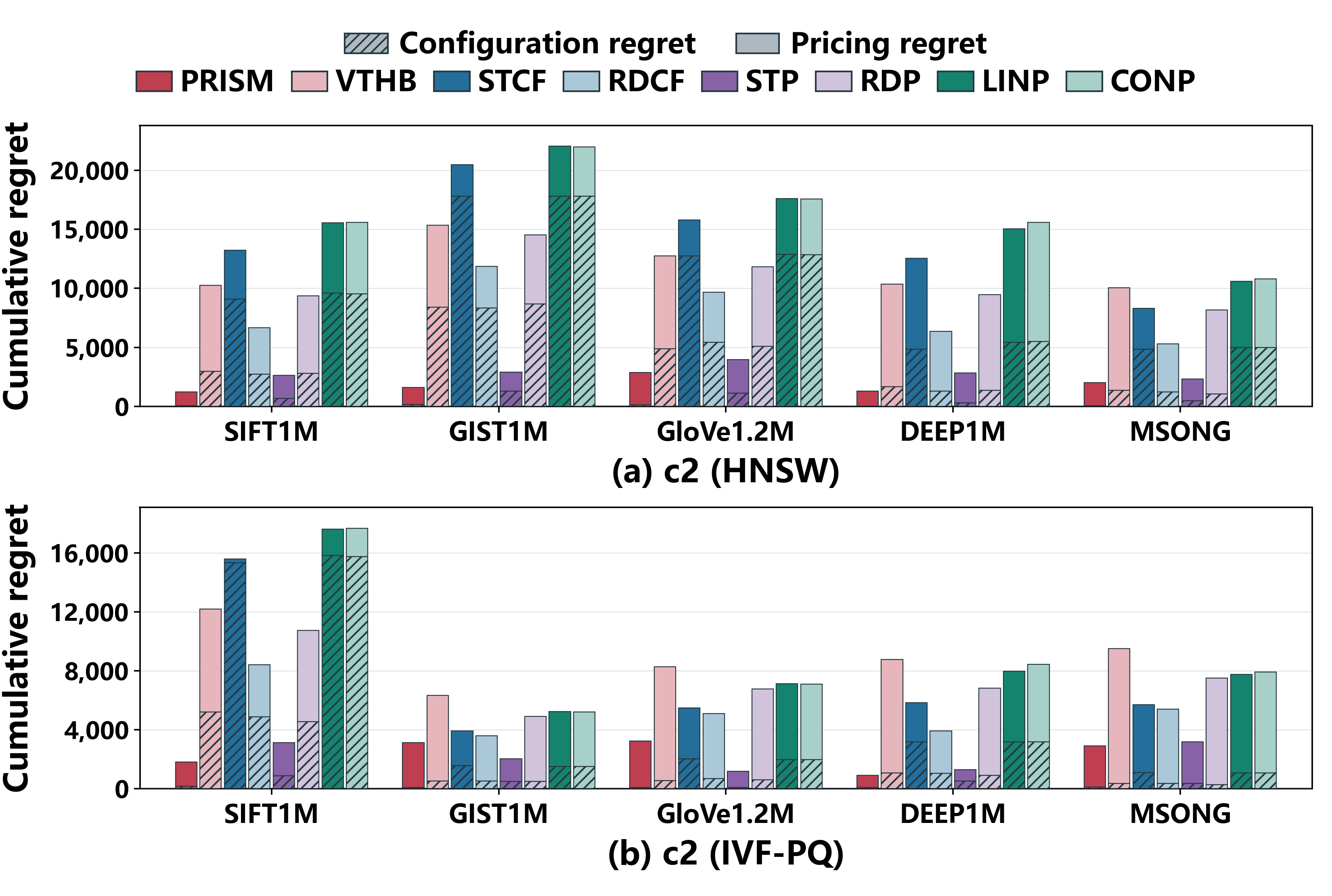}
  \caption{Cumulative regret under \texttt{c2} on five datasets.}
  \label{fig:compare-regret-c2}
\end{figure}

\begin{figure}[t]
  \centering
\includegraphics[width=\linewidth]{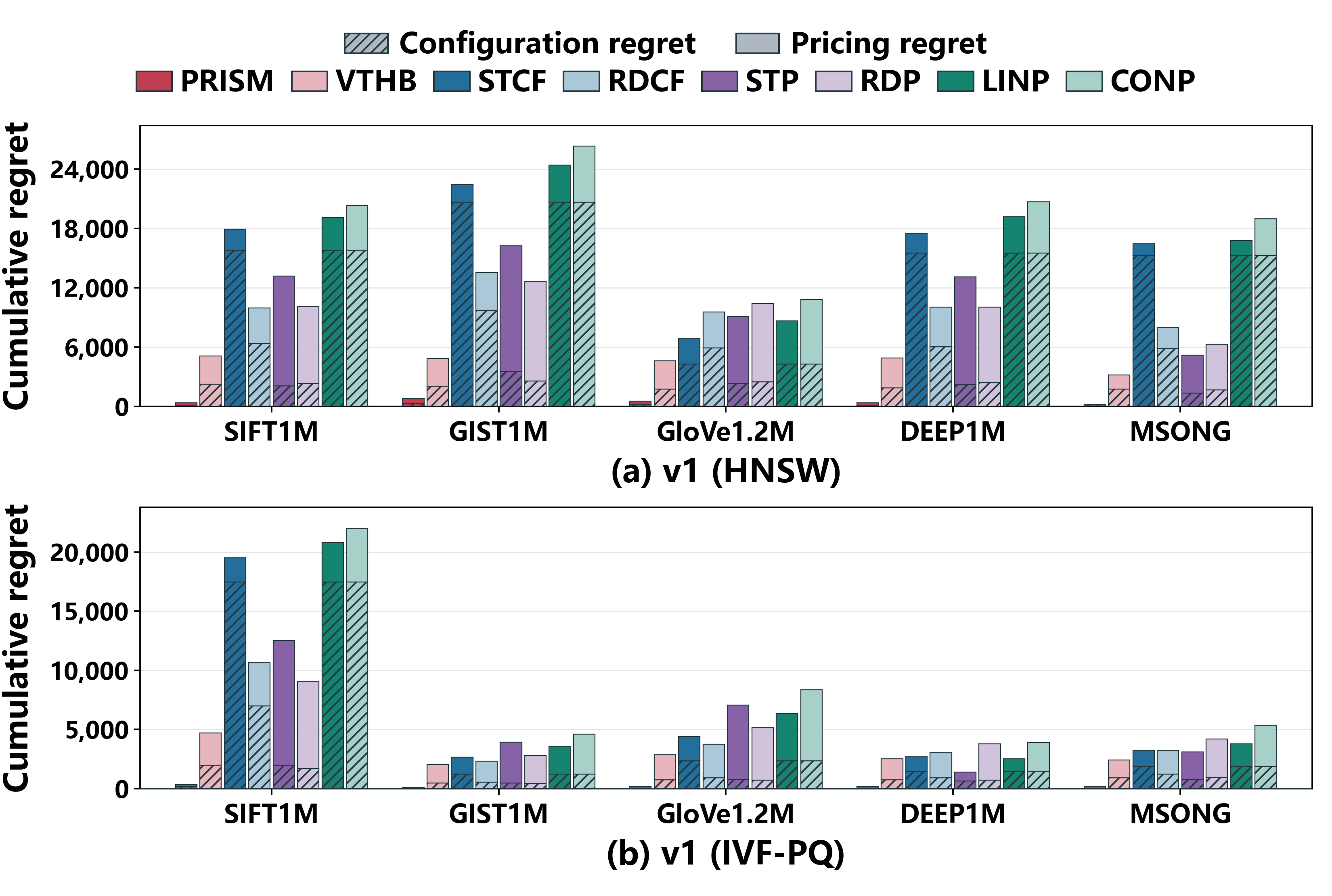}
  \caption{Cumulative regret under \texttt{v1} on five datasets.}
  \label{fig:compare-regret-v1}
\end{figure}

Figures~\ref{fig:compare-regret-s4} to~\ref{fig:compare-regret-v1} compare the eight strategies' cumulative regret on five datasets under \texttt{s4}, \texttt{c2}, and \texttt{v1}, with HNSW and IVF-PQ shown together.
For round \(t\), \(R_t^\star\) is the expected reward of the best feasible configuration and price, and \(R_t^{z}\) is the expected reward of the best price on the chosen configuration.
Cumulative regret splits into configuration regret and pricing regret,
\begin{equation}
\mathrm{Regret}_T=\sum_{t=1}^{T}(R_t^\star-R_t)
=\sum_{t=1}^{T}(R_t^\star-R_t^{z})+\sum_{t=1}^{T}(R_t^{z}-R_t).
\label{eq:regret-decomp}
\end{equation}
The first sum is the loss from a configuration that remains worse than the best configuration even at its own best price.
The second sum is the loss from the posted price on the chosen configuration.
In the figures the hatched part is configuration regret and the solid part is pricing regret.

\begin{figure}[t]
  \centering
\includegraphics[width=\linewidth]{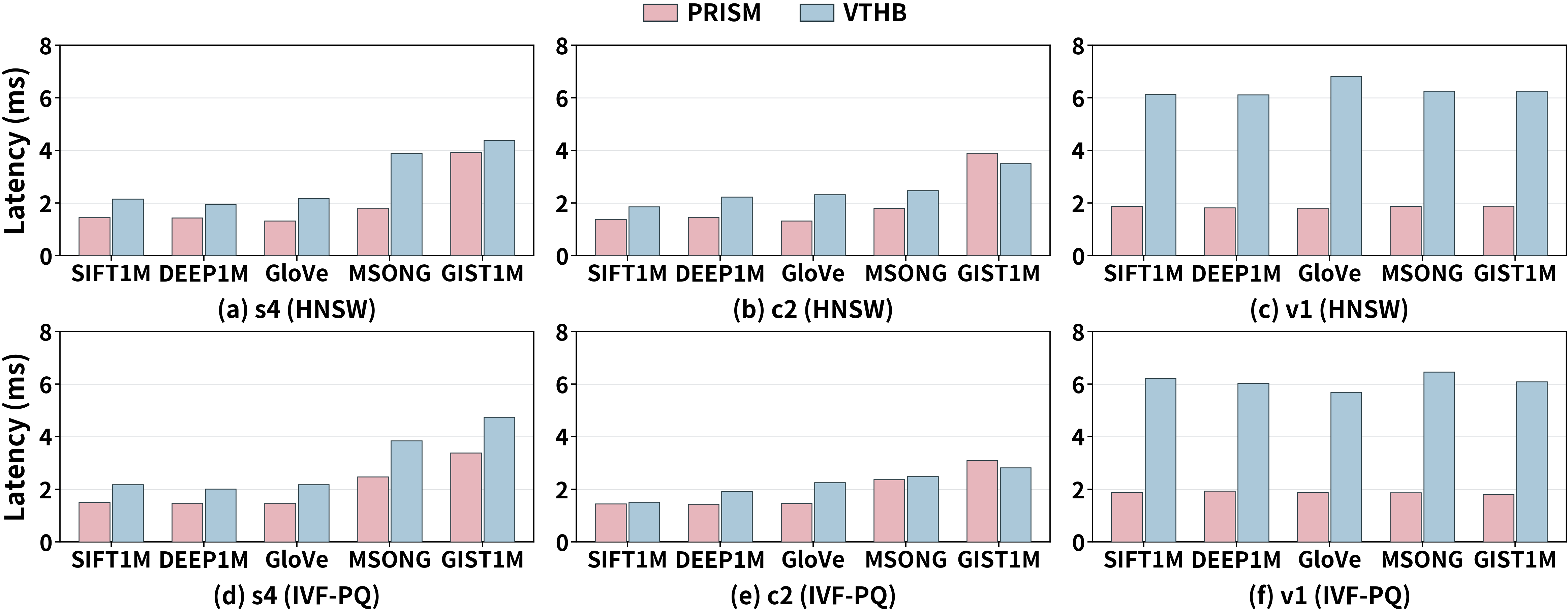}
  \caption{End-to-end latency between PRISM and VTHB under \texttt{s4}/\texttt{c2}/\texttt{v1} on five datasets.}
  \label{fig:e2e-latency}
\end{figure}

PRISM's profile keeps configuration regret small. On SIFT1M with HNSW under \(\texttt{s4}\), \(82\) of the total \(694\) is configuration regret and \(612\) is pricing regret. STP's fixed price \(4.643\) lies near this price, so its pricing regret is \(1{,}424\), far below VTHB. It still exceeds PRISM because the price cannot move with the query, and configuration search leaves another \(713\). On \(\texttt{v1}\) the fixed price \(5.0\) leaves the high price these buyers accept. Pricing regret on SIFT1M becomes \(11{,}112\), and the total is \(13{,}183\), against \(357\) for PRISM.

% VTHB ignores satisfaction, so its price stays at \(6.36\). On Deep1M with HNSW, recall still reaches \(0.94\), and \(9{,}586\) of the regret \(11{,}241\) is pricing regret. 
On GIST1M, configuration search does not hold recall, and configuration regret rises to \(9{,}423\). RDP draws prices at random, so its pricing regret on SIFT1M is \(6{,}755\), against \(1{,}424\) for STP, which uses the same configuration search. RDCF learns a price near \(5.2\) and lowers pricing regret to \(3{,}340\), while its random configurations leave \(2{,}670\). STCF locks the middle intensity. Its configuration regret is \(8{,}990\) on SIFT1M and \(17{,}756\) on GIST1M, where that intensity has recall \(0.42\). LINP and CONP lock the same intensity and add the regret of polynomial pricing. Workload \(\texttt{c2}\) keeps the same split.

Once recall has saturated, a lower regret is no longer a higher reward. GIST1M with IVF-PQ keeps recall near \(0.39\). PRISM lowers the price to \(2.97\), and its pricing regret under \(\texttt{s4}\) is \(3{,}692\). STP's \(4.643\) is closer to the better price for that configuration, so its total regret is \(1{,}920\), while the two rewards stay nearly equal. On GloVe1.2M with IVF-PQ, every intensity in STP's plan is recorded at recall \(0.03\), so the reference reward is only about \(1.1\) and the bar is about \(1{,}200\). 
% That short bar does not mean STP beats PRISM. On Deep1M with IVF-PQ under \(\texttt{v1}\), recall stays near \(0.67\), and the regrets of PRISM, STP, and VTHB fall together to \(167\), \(1{,}379\), and \(2{,}503\).
% PRISM accumulates $610$ on \texttt{s4} HNSW, $814$ on \texttt{c2} HNSW, and $917$ on \texttt{v1} HNSW.
% The corresponding VTHB totals are $10{,}601$, $10{,}480$, and $5,090$.
% On SIFT1M HNSW, the grid-priced STP accumulates $2{,}094$ under \texttt{s4} and $2{,}050$ under \texttt{c2}.
% Its \texttt{v1} total is $13,183$.

\subsubsection{End-to-end pricing latency comparison}

\begin{figure}[t]
  \centering
\includegraphics[width=0.9\linewidth]{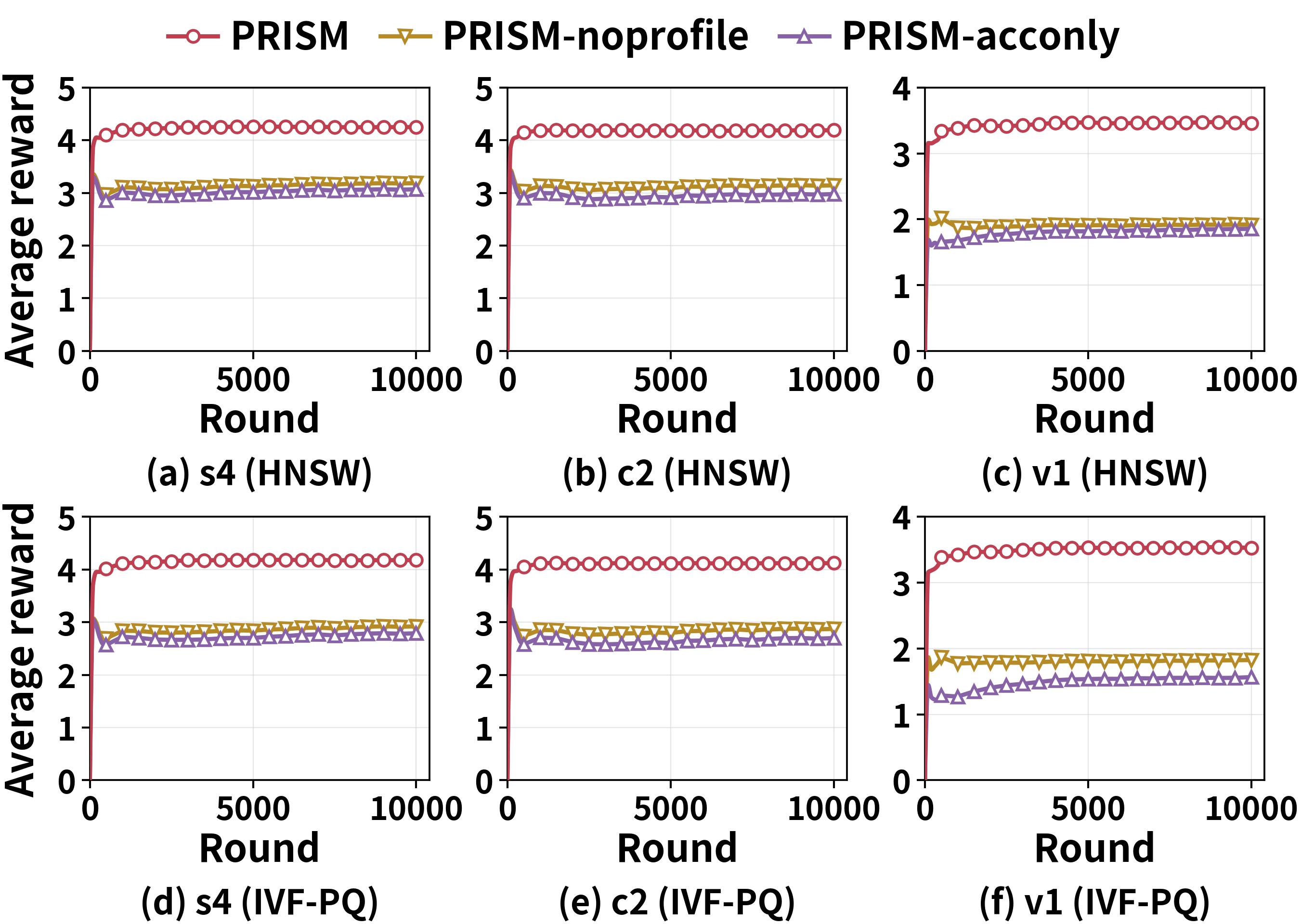}
  \caption{Average reward between PRISM, PRISM-noprofile, and PRISM-acconly under \texttt{s4}/\texttt{c2}/\texttt{v1} on SIFT1M.}
  \label{fig:prism-ablation-reward-sift}
\end{figure}
\begin{figure}[t]
  \centering
\includegraphics[width=0.9\linewidth]{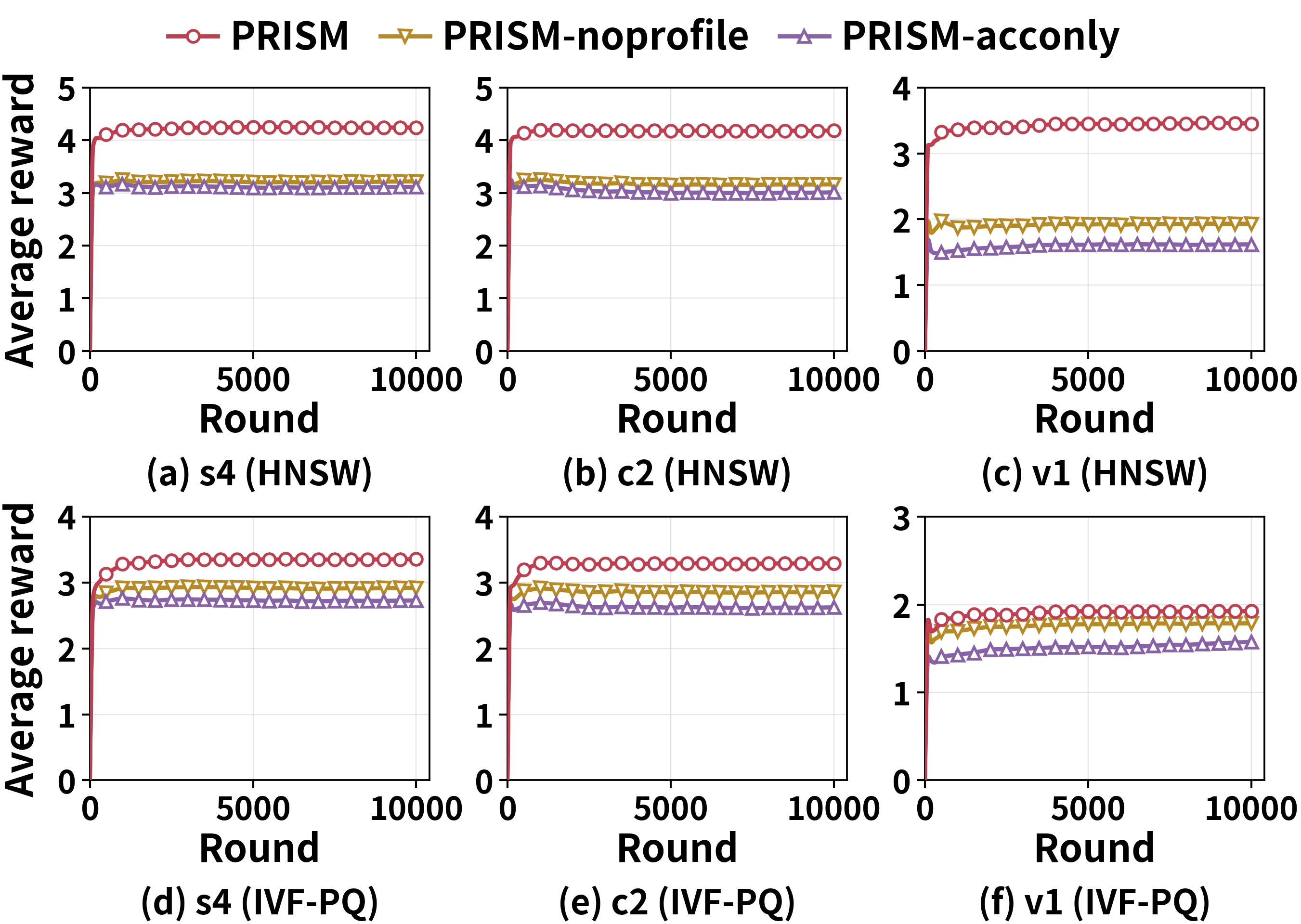}
  \caption{Average reward between PRISM, PRISM-noprofile, and PRISM-acconly under \texttt{s4}/\texttt{c2}/\texttt{v1} on DEEP1M}
  \label{fig:prism-ablation-reward-glove}
\end{figure}
We also evaluate end-to-end latency to estimate time cost for each strategy. Figure~\ref{fig:e2e-latency} reports the pricing latency of PRISM and VTHB on the five datasets.

STP selects a configuration and posts a constant price, so it is the fastest on \texttt{s4} and \texttt{c2}, ahead of both online strategies. RDP adds one random price and is usually next. PRISM moves ahead of RDP when difficulty estimation dominates that draw. RDCF stays near VTHB. STCF, LINP, and CONP lock the configuration and then solve a price model, so they finish last. Workload \texttt{v1} keeps this order, and its time is almost entirely the decision.

PRISM is faster than VTHB on \texttt{s4} and on \texttt{c2} outside GIST1M. On GIST1M, PRISM is slow because the vectors have 960 dimensions. Difficulty estimation grows with that dimension, and the decision still scores every feasible plan with the acceptance model and the satisfaction model. Under \texttt{c2} these two costs place PRISM behind VTHB. Under \texttt{v1} the time is almost entirely the decision, and PRISM remains ahead of VTHB.

Overall, PRISM leads the baselines on reward and cumulative regret, and its pricing latency stays below VTHB on average. The reward lead is largest when the price follows the buyer and the configuration still holds recall, and it shrinks once the index cannot raise recall. PRISM's remaining regret is mostly pricing regret, while VTHB also carries configuration regret. STP and RDP make the fastest pricing decisions, and PRISM is usually next.

\subsection{Ablation study}
\label{sec:eval-ablation}
%我们对prism做消融实验,
%报告prism,prism-noprofile,prism-acconly在8个负载5个数据集的实验结果数据(reward,regret,latency).

%图片展示在s4,c2和v1三个负载的reward和遗憾结果,表格展示latency.

\begin{figure}[t]
  \centering
\includegraphics[width=0.9\linewidth]{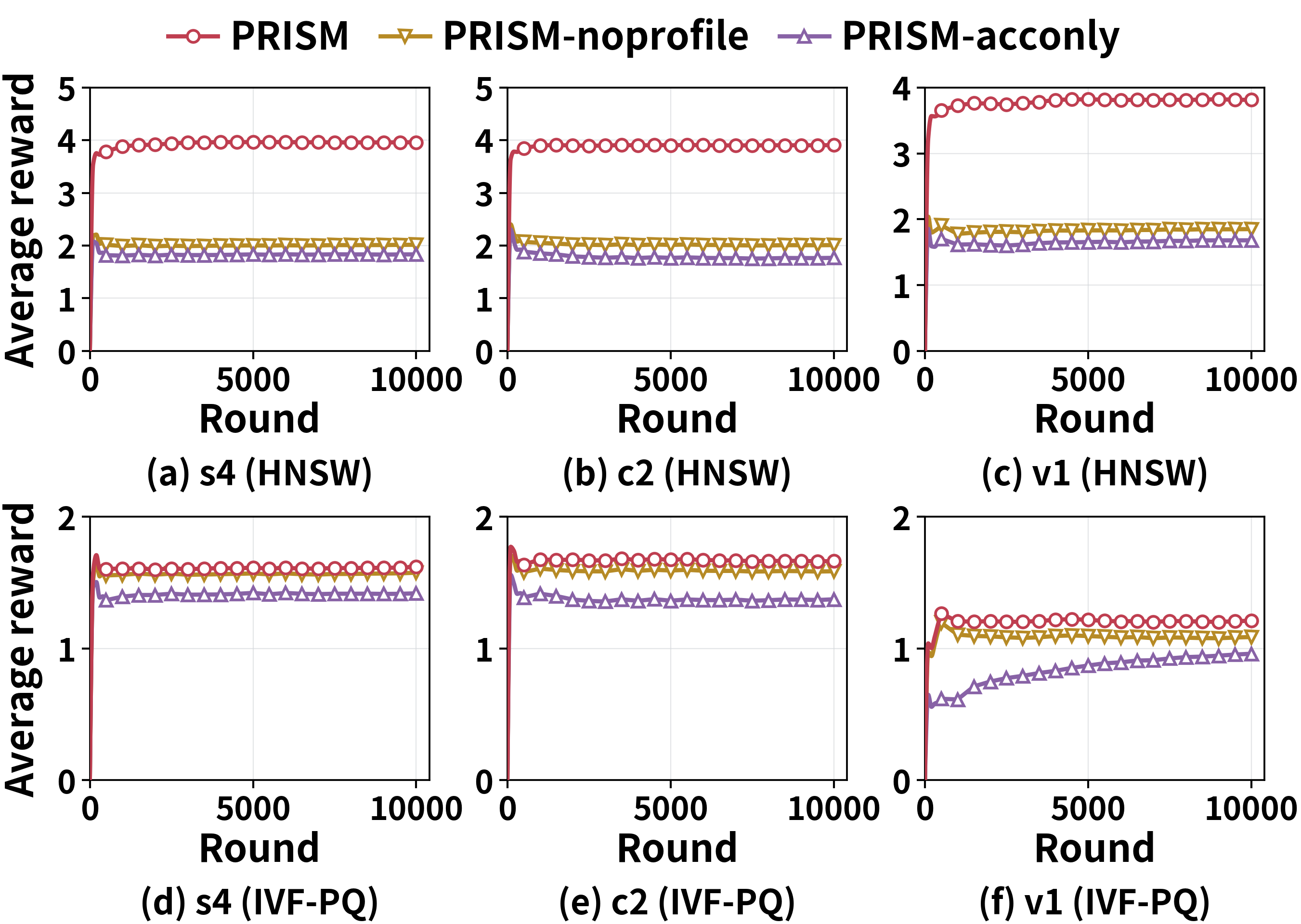}
  \caption{Average reward between PRISM, PRISM-noprofile, and PRISM-acconly under \texttt{s4}/\texttt{c2}/\texttt{v1} on GIST1M.}
  \label{fig:prism-ablation-reward-gist}
\end{figure}

\begin{figure}[t]
  \centering
  \includegraphics[width=0.9\linewidth]{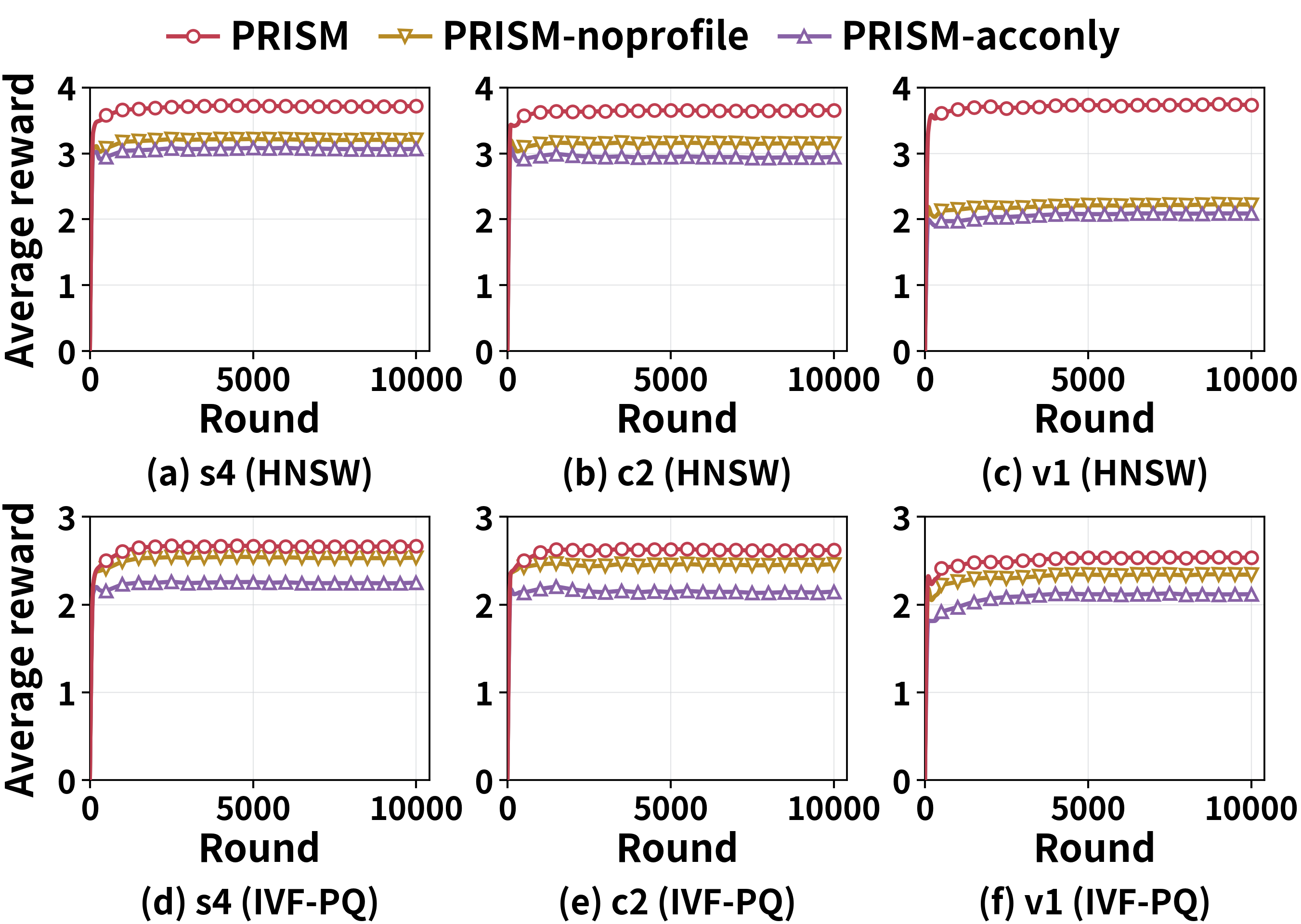}
  \caption{Average reward between PRISM, PRISM-noprofile, and PRISM-acconly under \texttt{s4}/\texttt{c2}/\texttt{v1} on MSONG}
  \label{fig:prism-ablation-reward-msong}
\end{figure}

\begin{figure}[t]
  \centering
  \includegraphics[width=\linewidth]{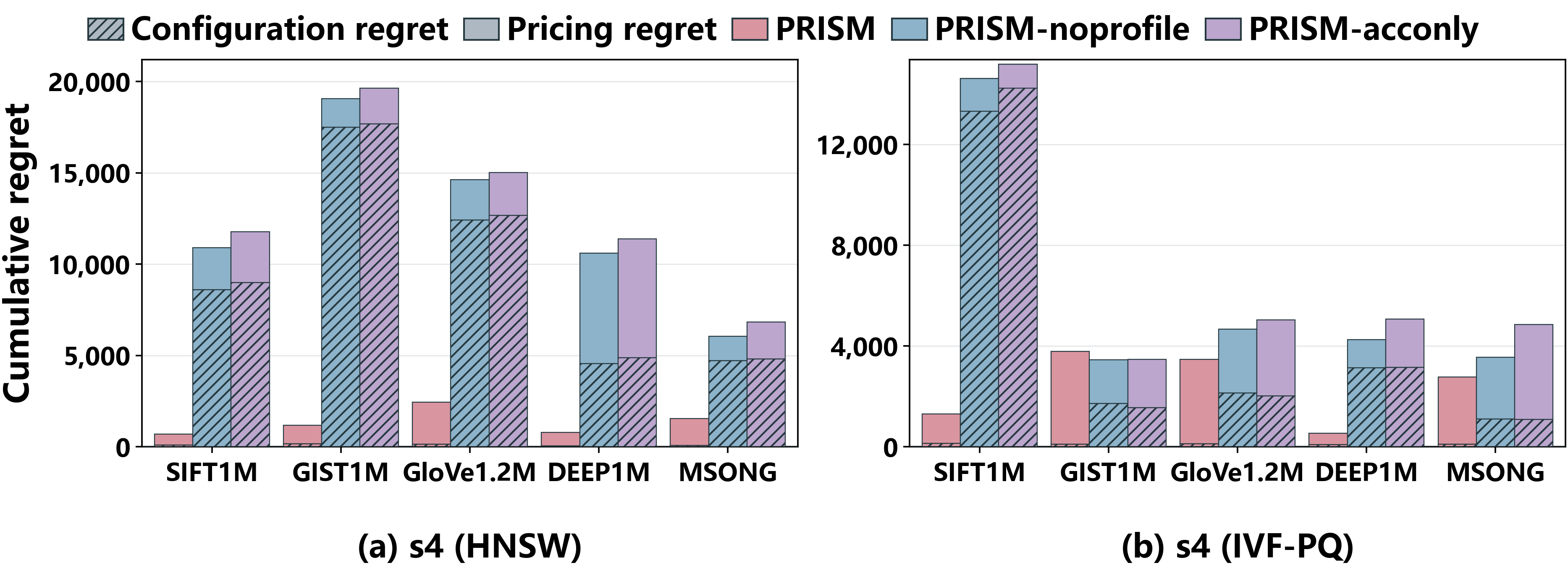}
  \caption{Cumulative regret between PRISM, PRISM-noprofile, and PRISM-acconly under \texttt{s4} on five datasets.}
  \label{fig:prism-ablation-regret-s4}
\end{figure}

\begin{figure}[t]
  \centering
  \includegraphics[width=\linewidth]{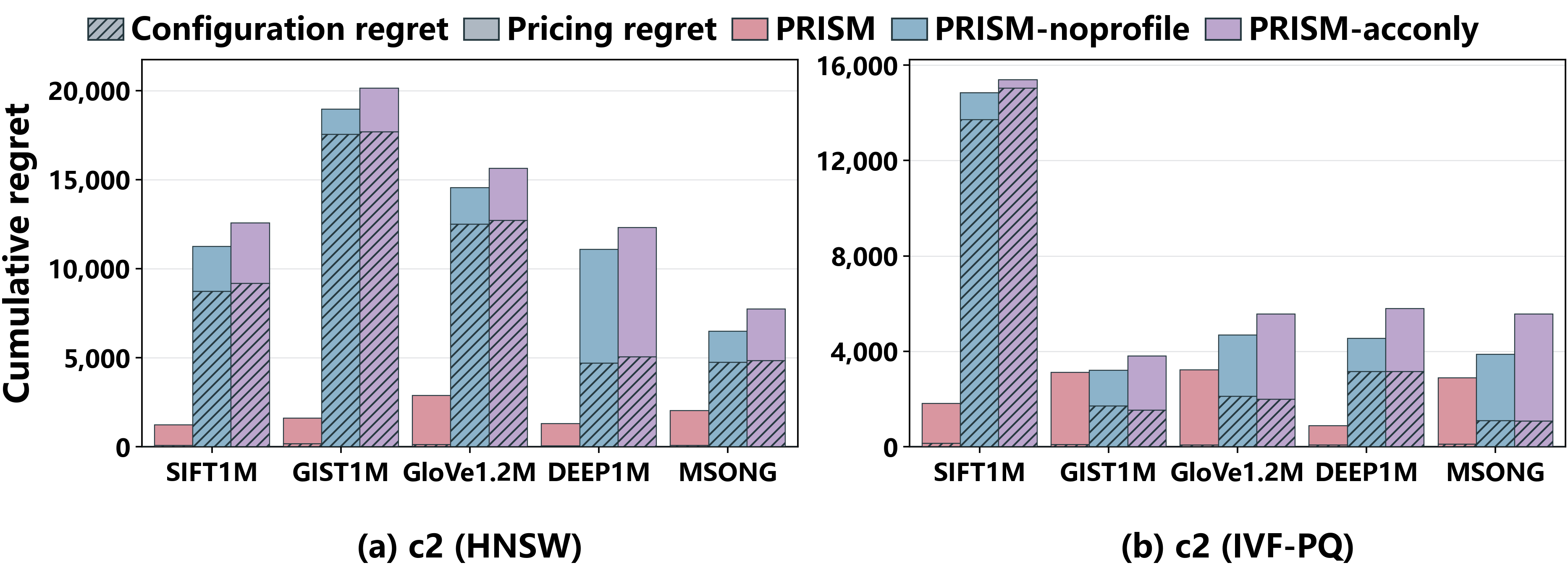}
  \caption{Cumulative regret between PRISM, PRISM-noprofile, and PRISM-acconly under \texttt{c2} on five datasets.}
  \label{fig:prism-ablation-regret-c2}
\end{figure}

\begin{figure}[t]
  \centering
  \includegraphics[width=\linewidth]{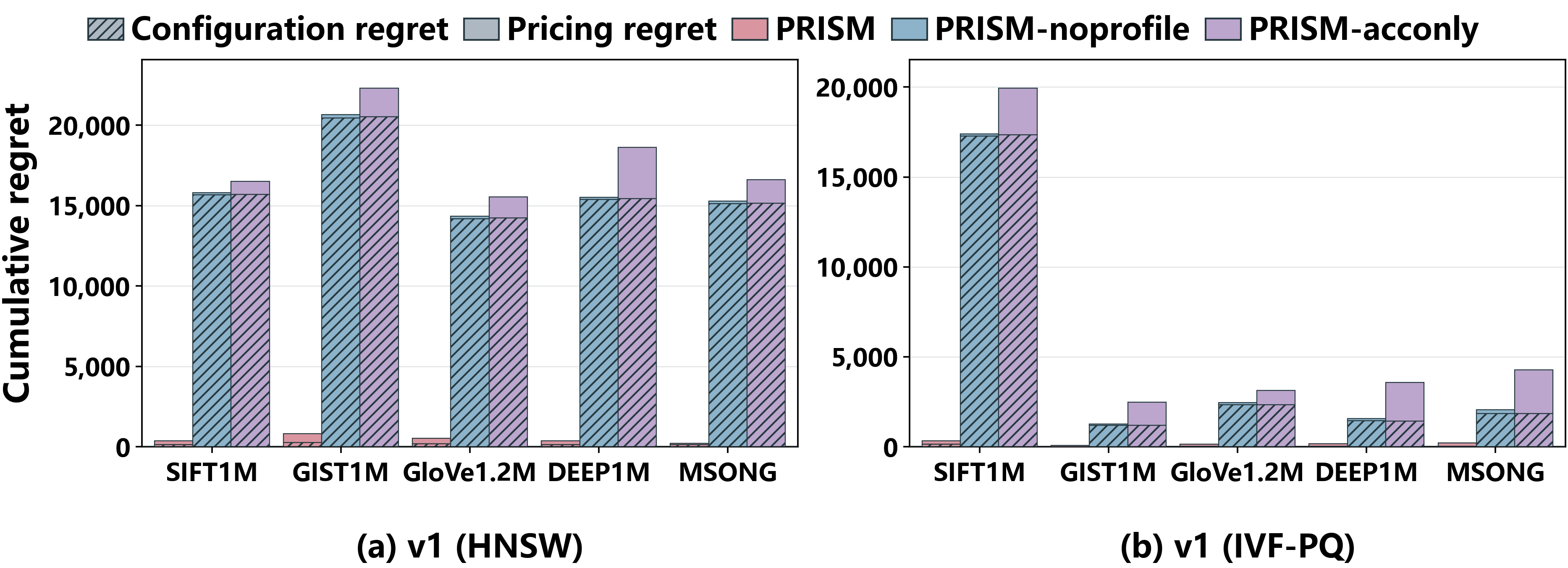}
  \caption{Cumulative regret between PRISM, PRISM-noprofile, and PRISM-acconly under \texttt{v1} on five datasets.}
  \label{fig:prism-ablation-regret-v1}
\end{figure}

The PRISM ablation compares full PRISM, PRISM-noprofile, and PRISM-acconly on the eight workloads, five datasets, and both indexes.
Full PRISM uses the offline profile and learns both acceptance and satisfaction.
PRISM-noprofile removes the offline profile.
PRISM-acconly keeps the profile and trains on acceptance feedback only. Figures~\ref{fig:prism-ablation-reward-sift} to  ~\ref{fig:prism-ablation-reward-msong} show  average reward under \texttt{s4}, \texttt{c2}, and \texttt{v1}, while Figures~\ref{fig:prism-ablation-regret-s4} to  ~\ref{fig:prism-ablation-regret-v1} show the cumulative regret.
\begin{figure}[t]
  \centering
  \includegraphics[width=0.9\linewidth]{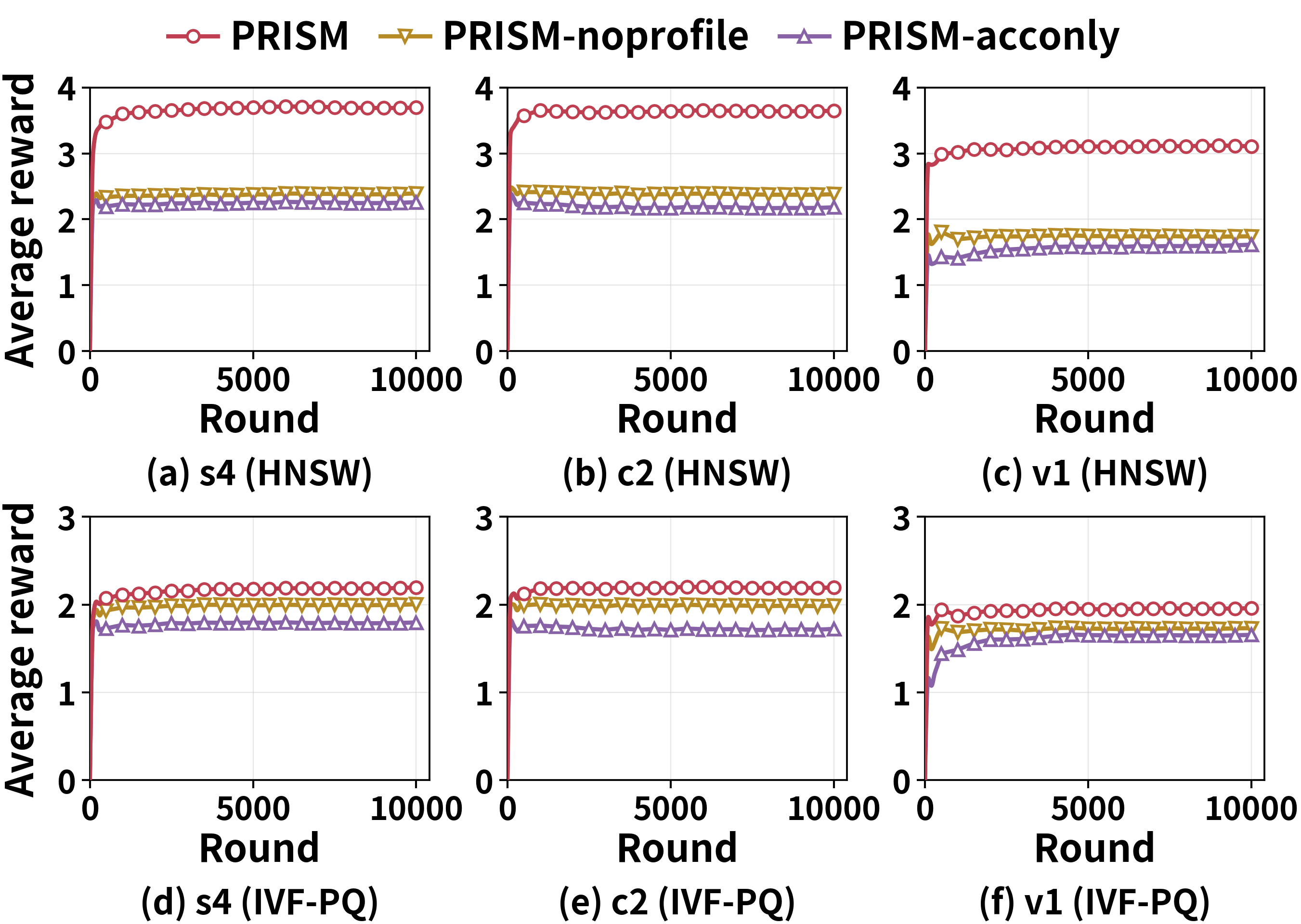}
  \caption{Average reward between PRISM, PRISM-noprofile, and PRISM-acconly under \texttt{s4}/\texttt{c2}/\texttt{v1} on GloVe1.2M}
  \label{fig:prism-ablation-reward-glove}
\end{figure}

% On the seven marketplace workloads, removing the profile changes the final reward only slightly, while training on acceptance alone lowers it on every cell.
% Under \texttt{s4} on SIFT1M HNSW, the rewards are $4.249$, $4.222$, and $3.068$, and the cumulative regrets are $610$, $905$, and $11,069$.
% The acceptance-only regret splits into configuration regret $8,984$ and pricing regret $2,085$, against $82$ and $528$ for full PRISM.
% Under \texttt{c2} on the same index, the rewards are $4.191$, $4.177$, and $2.977$, and the regrets are $814$, $997$, and $11{,}942$.
% On Deep1M HNSW under \texttt{s4}, acceptance-only lowers the reward from $4.242$ to $3.113$ and raises the regret from $559$ to $5,982$.
% Satisfaction therefore changes both the selected retrieval configuration and the posted price.
% The single-type workload \texttt{s1} leaves a smaller gap.
% On SIFT1M HNSW, acceptance-only finishes at $3.867$ against $4.028$ for full PRISM, and the regret rises from $186$ to $1{,}322$.
% Workload \texttt{s5} widens that gap, from $2.309$ to $1.543$ on the same cell.
PRISM obtains the highest average reward in all experiments. 
On SIFT1M with HNSW under \texttt{s4}, PRISM reaches recall 0.993, price 5.16, and reward 4.249. Both ablations fall to recall 0.720. PRISM-noprofile lowers the price to 4.72 and finishes at 3.185. PRISM-acconly stays at 5.16 on all five datasets and finishes at 3.068. 
Where the index leaves little recall to gain, PRISM and PRISM-noprofile finish close together. On GIST1M with IVF-PQ under \texttt{s4} the rewards are 1.620 and 1.576, while PRISM-acconly finishes at 1.419. 
% Under \texttt{v1} the loss is configuration regret. On SIFT1M with HNSW, recall falls from 0.948 to 0.604 and the response rate from 0.438 to 0.223, so configuration regret rises from 138 to 15,658 while the price stays near 8.9. PRISM-acconly then raises the pricing regret from 128 to 794.
% Workload \texttt{v1} makes the profile consequential.
% On SIFT1M HNSW, the rewards are $3.460$, $1.918$, and $1.853$, and the regrets are $357$, $15{,}786$, and $16{,}496$.
% PRISM-noprofile places $15{,}658$ of its regret in the configuration term, against $138$ for full PRISM, while its pricing regret is $128$ against $219$.
% PRISM-acconly keeps that configuration loss and raises the pricing regret to $794$.
% On SIFT1M IVF-PQ, the same pricing term rises from $172$ to $2,605$.
% On GIST1M HNSW, the rewards are $3.813$, $1.850$, and $1.680$, with regrets $819$, $20{,}645$, and $22{,}302$.
% On this workload both ablations concentrate on the lowest retrieval intensity, efSearch $16$ for HNSW and nprobe $8$ for IVF-PQ.
% The offline profile is what lets full PRISM leave that configuration.

On HNSW under \texttt{s4}, both ablations lock $z_s=16$, so the added regret is mostly configuration. On SIFT1M, PRISM finishes at 694, of which 82 is configuration. PRISM-noprofile finishes at 10,887, of which 8,594 is configuration, and PRISM-acconly at 11,776, of which 8,984 is configuration. The further increase is pricing, from 2,293 to 2,792, because the price stays at 5.16. On GIST1M the configuration term reaches 17,500 and 17,670, against 169 for PRISM, because recall falls from 0.886 to 0.425. Workload \texttt{c2} keeps this split.

Where the lowest intensity already has nearly the best recall, the configuration term stays small and PRISM-acconly adds pricing regret. On MSONG with IVF-PQ under \texttt{s4}, configuration regret is 96, 1,094, and 1,077, while pricing regret is 2,672, 2,455, and 3,772. On GIST1M with IVF-PQ the totals are close, at 3,786, 3,448, and 3,461. PRISM's bar is almost all pricing, 3,692, against a profiled oracle of 2.00 and a realized reward of 1.620. PRISM-noprofile's shorter bar has a lower profiled oracle, 1.92, and a lower realized reward, 1.576. Under \texttt{v1}, PRISM-noprofile's bar is configuration regret. On SIFT1M with HNSW it is 15,658 of 15,786, against 138 of 357 for PRISM, while the price stays near 8.9. PRISM-acconly keeps that configuration term and raises pricing regret from 128 to 794. On Deep1M with IVF-PQ the same pricing term rises from 123 to 2,144, and the totals are 167, 1,567, and 3,580.


In conclusion, the ablation shows the two modules contribute separately: profiling prices each configuration's recall and cost so PRISM skips weak intensities, while the marketplace module keeps pricing regret from rising by learning acceptance and satisfaction. Together they give full PRISM the highest reward; the gap narrows only when stronger configurations add little recall.

\subsection{Sensitivity analysis}
\label{sec:eval-alpha}
We use $\alpha_p=7$, a value near the upper-middle of the pricing interval, as the default price weight in the satisfaction offset. To evaluate sensitivity to this parameter, we rerun PRISM with $\alpha_p\in\{3,5,9\}$ on five datasets, using both index types and eight workloads.
On SIFT1M and Deep1M workloads with HNSW, the average reward moves by at most $0.030$ relative to $\alpha_p=7$. A change in the price weight moves the posted price and the satisfaction after acceptance in opposite directions, and on these runs the two effects offset each other. The largest movement is $0.289$, on MSONG with IVF-PQ under \texttt{s2} at $\alpha_p=3$. The posted price rises from $3.64$ to $4.34$, and satisfaction after acceptance falls from $0.600$ to $0.457$. The results for each setting are reported in the anonymous code repository.

\section{Conclusion}
\label{sec:conclusion}

In this paper, we present PRISM, a dynamic pricing system for vector retrieval services.
PRISM profiles retrieval traces offline to measure the recall and latency of each retrieval configuration and estimate its computational cost, enabling low-cost estimation of candidate configurations.
It further learns buyers' willingness to pay from acceptance feedback and their sensitivity to retrieval quality and latency from post-retrieval satisfaction feedback.
By integrating these estimates, PRISM selects an appropriate retrieval configuration and price for each query.
Experiments on five datasets using HNSW and IVF-PQ under diverse marketplace conditions show that PRISM improves average reward by 32.45\%-94.56\%, reduces cumulative regret by 72.69\%-83.16\%, and decreases end-to-end pricing latency by 26.53\%-42.42\% compared with the state-of-the-art VTHB.

\bibliographystyle{ACM-Reference-Format}
\bibliography{sample}

\end{document}